\RequirePackage[T1]{fontenc}
\documentclass[a4paper,fleqn]{cas-sc}
\usepackage{amsmath,amssymb,bm,graphicx,booktabs,array,tabularx,placeins,url,capt-of}
\usepackage[numbers,sort&compress]{natbib}
\newcommand{\upmicro}{\textmu}
\DeclareFontFamily{TU}{tnr}{}
\DeclareFontShape{TU}{tnr}{m}{n}{<->"[texgyretermes-regular.otf]:mapping=tex-text"}{}
\DeclareFontShape{TU}{tnr}{b}{n}{<->"[texgyretermes-bold.otf]:mapping=tex-text"}{}
\DeclareFontShape{TU}{tnr}{m}{it}{<->"[texgyretermes-italic.otf]:mapping=tex-text"}{}
\DeclareFontShape{TU}{tnr}{b}{it}{<->"[texgyretermes-bolditalic.otf]:mapping=tex-text"}{}
\DeclareFontShape{TU}{tnr}{bx}{n}{<->ssub * tnr/b/n}{}
\DeclareFontShape{TU}{tnr}{bx}{it}{<->ssub * tnr/b/it}{}
\DeclareFontShape{TU}{tnr}{m}{sl}{<->ssub * tnr/m/it}{}
\DeclareFontShape{TU}{tnr}{b}{sl}{<->ssub * tnr/b/it}{}
\DeclareFontShape{TU}{tnr}{m}{sc}{<->ssub * tnr/m/n}{}

\renewcommand{\ttdefault}{tnr}
\RenewDocumentCommand{\printorcid}{}{}
\ExplSyntaxOn
\cs_set:Npn \__first_footerline:
  {
    \group_begin:
    \small \sffamily
    \ifnum\theblind>0\relax
    \else
      \__short_authors:
    \fi
    \group_end:
  }
\ExplSyntaxOff
\begin{document}

\shorttitle{Ultrasonic Tomography of Geomaterials with Adaptive Regularization and Change-Point Pooling}
\shortauthors{Bi et al.}
\title[mode=title]{Ultrasonic Tomography of Geomaterials with Adaptive Regularization and Change-Point Pooling}

\author[1]{Shuijin~Bi}
\ead{shuijin3@connect.hku.hk}
\author[2]{Qingchun~Hu}
\ead{qingchun.hu@csu.edu.cn}
\author[2]{Longjun~Dong}
\ead{lj.dong@csu.edu.cn}
\author[3]{Hui~Wei}
\ead{wh@csust.edu.cn}
\author[1]{S\'ergio~D.~N.~Louren\c{c}o}
\cormark[1]
\ead{lourenco@hku.hk}
\affiliation[1]{organization={Department of Civil Engineering, The University of Hong Kong},city={Hong Kong SAR},country={China}}
\affiliation[2]{organization={School of Resources and Safety Engineering, Central South University},citysep={},city={Changsha},postcode={410083},country={China}}
\affiliation[3]{organization={School of Transportation, Changsha University of Science and Technology},citysep={},city={Changsha},postcode={410114},country={China}}
\cortext[1]{Corresponding author}

\begin{abstract}
Ultrasonic travel-time tomography maps the wave velocity inside geomaterials. When few paths cross a specimen, timing errors can make a uniform material appear heterogeneous, and conventional criteria for the regularization parameter can amplify these errors or smooth out real variations. This study proposes a rule that compares the estimated reduction in error with its uncertainty to decide whether to depart from a uniform velocity field and, if so, how strongly to smooth the reconstruction. When rays bend, numerical-error estimates screen the paths and weight their travel times. For monitoring, change-point pooling detects changes in a sequence of measurements and inverts the averaged travel times between them. In 32 simulated straight-ray conditions, the error of the rule was at most 1.149 times that of the best conventional method of each condition (identified only with the true field), against 1.620--3.195 times for six conventional methods. In simulated monitoring sequences of 16 measurements with fixed paths and 1~\upmicro s timing errors, change-point pooling detected a step change in 97.4\% of the sequences, against at most 60.6\% when the same detection procedure was applied to joint-inversion fields. On two three-layer specimens, the rule found the faster and the slower middle layer at their design height in 95\% and 100\% of 2000 resamples of the recorded waveforms and had the lowest median error of four methods. One rule selects the regularization parameter in every test, and the detected changes set the monitoring periods.
\end{abstract}


\maketitle

\section{Introduction}
\label{sec:intro}

The behaviour of foundations, slopes, tunnels and other geotechnical structures depends on the internal state of the geomaterials they are built in. This state varies within a geomaterial, for example between layers of different composition and density, and it changes over time as the material cures, is loaded or is sheared. These differences and changes alter the stiffness and density of the material, and hence its ultrasonic wave velocity \cite{FS01,HNM86}. Velocity distributions estimated over time therefore show where the internal state differs and when it changes. Ultrasonic travel-time tomography estimates such a distribution from the travel times of waves along many paths between transducers \cite{R1,R2}. Each travel time reflects the cumulative effect of the medium along its ray. Path coverage, shaped by transducer placement \cite{T2} and by which arrivals can be picked, determines which spatial variations the data constrain \cite{R3,R4}. Timing errors further limit how precisely these variations can be distinguished \cite{R5}. Both limits apply to each data set, the travel times of all paths measured at one time. Between measurements, the paths in use change with the picked arrivals and the velocity field, and the timing errors change with the signal quality. What a data set can resolve therefore changes from one to the next.

Because a data set leaves some spatial variations unconstrained, different velocity distributions can fit the same travel times. Existing methods reduce this nonuniqueness with prior information about the field. Regularization stabilizes the estimate against noise by adding a constraint on the solution \cite{C4}. Total-variation regularization, for example, favours piecewise-smooth fields and allows sharp changes \cite{R8}. Truncated singular value decomposition (TSVD) restricts estimation to well-constrained parameter combinations \cite{C5,T4}, and subspace methods restrict model updates to a few search directions \cite{K88}. Bayesian approaches treat forward-model approximation errors statistically \cite{R10} and quantify uncertainty through posterior statistics \cite{R11}. Transdimensional tomography links model complexity to data uncertainty \cite{R12}. Each of these methods has a setting that controls how far the estimate can move from the prior information: a regularization parameter, a truncation level, or the prior and error model. Conventional criteria choose the regularization parameter or the truncation level from the data. The L-curve takes the corner of the curve of solution size against data misfit \cite{C4}. Generalized cross-validation (GCV) minimizes an estimate of the prediction error and needs no estimate of the noise level \cite{R15}. The discrepancy principle (DP) matches the data misfit to a known level of the timing errors \cite{FO04}. Each criterion works well when its own assumptions hold, such as white errors and a reasonably large signal-to-noise ratio for the L-curve analysis \cite{C4}. Bayesian approaches likewise fix an error model in advance, such as independent Gaussian errors of equal size on all paths \cite{R11}. Because the paths and the timing errors change between measurements, the criterion that gives the lowest error can change from one data set to the next. A rule is therefore needed that decides for each data set how far the estimate can move from the prior information.

Conventional criteria choose the parameter for a linear problem, in which the rays are fixed. Two properties of ultrasonic tomography go beyond this setting: the rays bend with the velocity field, and during monitoring the field is estimated for each data set in turn. Because the rays bend, the travel times depend nonlinearly on the field, and the estimate is found by iteration. Each iteration solves a regularized linear problem. In a study on nonlinear model updating for damage identification, each tested parameter value was held fixed until the \mbox{Gauss--Newton} iteration converged, and GCV selected among the converged solutions \cite{WPP09}. The parameter can also be selected again for the linearized problem of each iteration \cite{HNK09,FO04}. These approaches use the same data throughout. With bent rays, however, the usable paths change as the estimate changes. An estimate can therefore be taken as the result only after a check shows that its paths are still the usable ones. During monitoring, time-lapse methods couple successive fields by temporal regularization \cite{R16,T3,LIT12,LIT15}, pool the data within periods defined in advance \cite{LIT06}, or detect change points in time series \cite{LIT01,LCLW23}. Temporal coupling stabilizes the fields, pooling adds data to each estimate, and change detection finds when the medium changes. These studies also report the limits of each choice. A strong temporal constraint can over-smooth small changes \cite{LIT12}, and better temporal resolution costs spatial resolution \cite{T3}. Inverting each period independently produced artefacts that the authors attributed to different data distributions and model resolutions \cite{LIT06}. In change detection, detection and imaging remain separate steps: the detected change points are left to a subsequent analysis \cite{LIT01}, or the field is imaged separately at selected load levels \cite{RZ25}. When the medium changes at times not known in advance, pooling periods cannot be set beforehand, and coupling across a change can smooth it. Monitoring therefore needs the detected changes to decide which data sets are pooled for each field estimate.

This study proposes a procedure with three parts, one for each of these needs. First, adaptive regularization selects the regularization parameter of each data set with one rule, from the travel times and their timing-error standard deviations. The rule minimizes an estimate of the change in expected squared error, penalized by the uncertainty of this estimate. When no tested value lowers the penalized error, the rule keeps the prior field, which is the uniform field assumed before the inversion. Second, the bent-ray iteration estimates the field when the rays bend. Before the inversion, the numerical errors of the predicted travel times are estimated. These estimates screen the paths and set their weights. The \mbox{Gauss--Newton} iteration keeps the parameter selected at the prior field. The iteration gives a field estimate only when the rays retraced at its estimate leave the paths used and the stopping tests unchanged. Third, change-point pooling divides the data sets into segments at change points detected in the travel times and inverts each segment with the same rule.

Section~\ref{sec:methods} describes the method. Section~\ref{sec:results} tests it with known fields: it compares the proposed rule with conventional methods, compares change-point pooling with joint inversion and with inversion of each data set alone, and examines the forward calculation and the iteration under bent rays. Section~\ref{sec:lab} applies the rule to measured travel times from four cured specimens, two of them with three layers. Sections~\ref{sec:discussion} and~\ref{sec:conclusion} discuss the results and conclude.

\section{Proposed method}
\label{sec:methods}

\begin{figure}[pos=!htb]
\centering
\includegraphics[width=\textwidth]{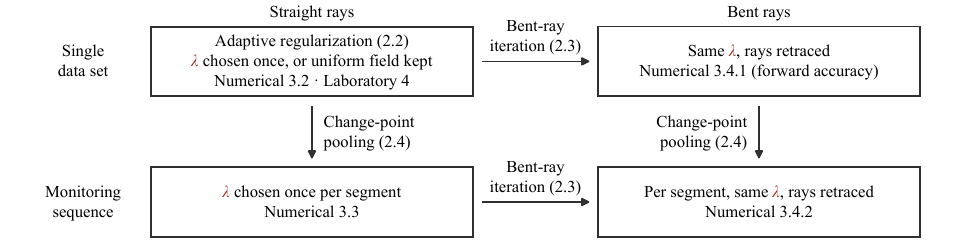}
\caption{Structure of the proposed method. Each arrow adds the part named beside it. The symbol \(\lambda\) denotes the regularization parameter.}
\label{fig:workflow}
\end{figure}

The method estimates a continuous slowness field from the measured travel times. Its core is adaptive regularization, extended to bent rays and to monitoring sequences (Fig.~\ref{fig:workflow}). The rule selects the regularization parameter \(\lambda\) once for each data set at the uniform prior field, and \(\lambda=\infty\) keeps this field. The bent-ray iteration keeps the selected \(\lambda\) while the rays are retraced. Change-point pooling averages the travel times within each detected segment of a monitoring sequence and applies the rule once to each segment.

\subsection{Measurement model and forward calculation}\label{sec:ieee-ii-a}

Ultrasonic travel time depends on the propagation path and slowness \(s(\boldsymbol{x})=1/v(\boldsymbol{x})\), the travel time per unit distance, where \(v(\boldsymbol{x})\) is the ultrasonic wave velocity at position \(\boldsymbol{x}\). Under an isotropic ray approximation, predicted travel time is the integral of slowness along the ray. Estimating slowness makes straight-ray inversion a linear problem and leaves the change of the ray path as the only nonlinearity with bent rays. The inversion uses known source--receiver positions and observed travel times \(t_p^{\mathrm{obs}}\), with \(p\) indexing the pairs.

The field is written as a uniform slowness plus smooth basis functions. The continuous slowness field is parameterized as
\begin{equation}
s(\boldsymbol{x})
=
s_0+\boldsymbol{\phi}(\boldsymbol{x})^{\mathrm T}\delta\boldsymbol a,
\label{eq:1}
\end{equation}
where \(s_0=1/v_0\) corresponds to a uniform reference velocity \(v_0\), \(\boldsymbol{\phi}(\boldsymbol{x})\) contains the values of dimensionless basis functions (Section~\ref{sec:specimen}), and \(\delta\boldsymbol a\) contains their unknown coefficients.

\begin{figure}[pos=!hb]
\centering
\includegraphics[width=120mm]{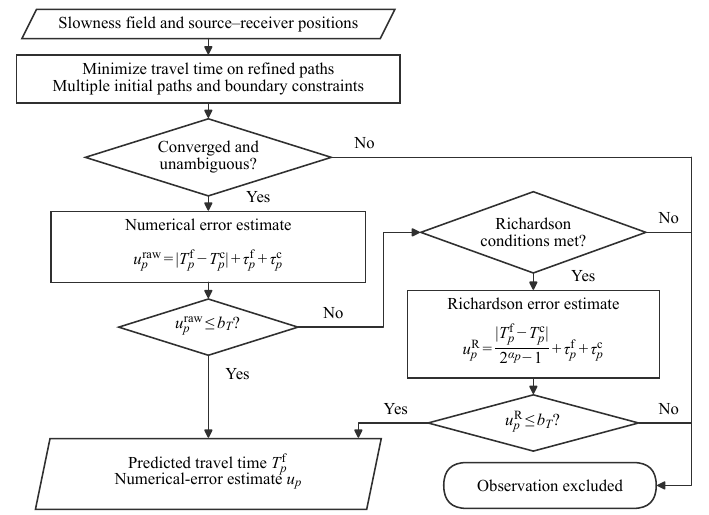}
\caption{Bent-ray calculation and numerical-error assessment for each source--receiver path, before the inversion. Rays are computed from several initial paths on successively refined paths, and the numerical error of the fastest one is estimated from the refinements, with Richardson extrapolation where needed. Paths without a near tie and with an error within the tolerance are kept, and their error estimates enter their weights.}
\label{fig:2}
\end{figure}

Following Fermat's principle, bent-ray paths minimize travel time between fixed source and receiver positions in the parameterized slowness field \cite{R13,T1}, with the ray kept inside the specimen or on its surface. Each predicted travel time carries an estimate of its discretization and integration errors (numerical-error estimate \(u_p\)). The path is refined by doubling its number of segments. The estimate \(u_p^{\mathrm{raw}}\) is the absolute difference between the coarse and fine travel times \(T_p^{\mathrm c}\) and \(T_p^{\mathrm f}\) of the final two refinement levels plus their integration-error estimates \(\tau_p^{\mathrm c}\) and \(\tau_p^{\mathrm f}\). If this estimate exceeds the prescribed numerical tolerance \(b_T\), the difference term can be replaced by a Richardson estimate of the discretization error, which extrapolates the refinement differences \cite{R14}. The estimate with this replacement is \(u_p^{\mathrm R}\). The extrapolation is used only when the differences between successive refinement levels keep one sign and shrink at each doubling, with an observed order of convergence \(\alpha_p\) close to the expected one (the Richardson conditions of Fig.~\ref{fig:2}). A path whose estimate still exceeds \(b_T\) is not used. A path is also not used when its two fastest rays, found from several initial paths, arrive within about \(b_T\) of each other, because its first arrival is then ambiguous. This assessment is applied before the inversion, in one or more reference fields fixed in advance (Section~\ref{sec:specimen}). It selects the paths and gives each of them a fixed numerical-error scale for the observation weights (Fig.~\ref{fig:2}).

A path is usable, and enters the inversion, when its travel-time minimization ends normally and its numerical-error estimate is within \(b_T\). Its ray must also not be a later arrival (checked below), and a single ray solution must remain, so that the derivatives of its travel time exist. A minimized travel time can belong to a later arrival, a ray that is only locally fastest, when a faster path exists elsewhere. Each path is therefore compared with graph paths \cite{M91}, the fastest connections through a network of nodes. A path is not used when its travel time exceeds the graph time by more than \(b_T\) plus the error estimates of both times.

\subsection{Estimation subspace and adaptive regularization}\label{sec:ieee-ii-b}

The travel times resolve only part of the field, and the proposed rule decides how strongly to update this part. The basis functions in \eqref{eq:1} differ in scale and spatial support. The coefficients are therefore normalized with the volume integrals of the products of the basis functions into dimensionless parameters \(\boldsymbol{\zeta}=\boldsymbol L^{\mathrm T}\delta\boldsymbol a/(s_0|\Omega|^{1/2})\), where \(\Omega\) is the specimen, \(|\Omega|\) its volume, and \(\boldsymbol L\) the lower Cholesky factor of \(\int_\Omega\boldsymbol{\phi}\boldsymbol{\phi}^{\mathrm T}\,\mathrm d\boldsymbol x=\boldsymbol L\boldsymbol L^{\mathrm T}\). The Euclidean norm of \(\boldsymbol{\zeta}\) then equals the spatial root-mean-square (RMS) slowness variation divided by \(s_0\).

A parameter combination is estimated only when the travel times resolve it at the precision of the timing errors. At the prior field, the unweighted Jacobian \(\boldsymbol J_0\) contains the derivatives of predicted travel times with respect to \(\boldsymbol{\zeta}\). The singular value decomposition (SVD) of \(\boldsymbol J_0\) gives orthogonal parameter combinations (the right singular vectors) and their travel-time sensitivities (the singular values \(\sigma_i\)). Following \cite{C5}, a combination is retained when its travel-time response to a variation of prescribed size \(a\) exceeds the timing uncertainty \(\eta_T\):
\begin{equation}
a\,\sigma_i(\boldsymbol J_0)>\eta_T,
\qquad
\eta_T
=
\max_{p\in\mathcal P}
\sqrt{\sigma_{\mathrm{obs},p}^{\,2}+b_T^{\,2}}.
\label{eq:2}
\end{equation}

Here, \(a\) is the spatial RMS slowness variation, relative to \(s_0\), that is to be resolved, \(\mathcal P\) is the set of paths usable at the prior field, and \(\sigma_{\mathrm{obs},p}\) is the timing-error standard deviation for pair \(p\). The criterion thus requires the upper bound \(\eta_T/\sigma_i\) on the standard deviation of the unweighted least-squares estimate of that combination to be smaller than \(a\). The right singular vectors that satisfy \eqref{eq:2} form \(\boldsymbol V_r\), whose \(r\) columns span the estimation subspace and remain fixed during the inversion.

Because the retained combinations still differ in sensitivity, regularization is needed to limit noise amplification. With the quadratic regularization form of \cite{C4}, the weighted objective in the estimation subspace is
\begin{equation}
\Phi_{\lambda}(\boldsymbol c)
=
\sum_{p\in\mathcal A}
\frac{
\bigl[
t_p^{\mathrm{obs}}
-
T_p(
\boldsymbol{\zeta}_{\mathrm{prior}}
+\boldsymbol V_r\boldsymbol c
)
\bigr]^2
}{
\sigma_{\mathrm{obs},p}^{\,2}+\bar u_p^{\,2}
}
+
\lambda\|\boldsymbol c\|_2^2.
\label{eq:3}
\end{equation}

The objective \(\Phi_\lambda\) is minimized over the \(r\) coefficients in \(\boldsymbol c\). The set \(\mathcal A\) contains the paths of \(\mathcal P\) still used in the current update, because paths can be removed during the iteration (Section~\ref{sec:ieee-ii-c}). The vector \(\boldsymbol{\zeta}_{\mathrm{prior}}\) specifies the prior field, \(T_p\) predicts travel time, and \(\lambda\geq0\) controls regularization strength. The fixed numerical-error scale \(\bar u_p\) is the largest estimate within the tolerance for pair \(p\) across the reference-field calculations. Combinations outside \(\boldsymbol V_r\) retain their prior values.

For each tested \(\lambda\), the rule estimates the error reduction and its uncertainty. The proposed rule selects \(\lambda\) once for each data set (the travel times of one acquisition) or for each pooled segment (Section~\ref{sec:segpool}), in the linearized problem at the prior field. Let \(\boldsymbol W\) be the diagonal matrix of the weights in \eqref{eq:3}, and let \(\boldsymbol W^{1/2}\boldsymbol J_0\boldsymbol V_r=\boldsymbol U_\gamma\boldsymbol\Gamma\boldsymbol Q^{\mathrm T}\) be a thin SVD with singular values \(\gamma_1\geq\cdots\geq\gamma_r>0\). The projected data \(\boldsymbol y=\boldsymbol U_\gamma^{\mathrm T}\boldsymbol W^{1/2}[\boldsymbol t^{\mathrm{obs}}-\boldsymbol T(\boldsymbol\zeta_{\mathrm{prior}})]\) are the weighted travel-time residuals at the prior field projected onto the \(r\) columns of \(\boldsymbol U_\gamma\). They have covariance \(\boldsymbol C_y=\boldsymbol U_\gamma^{\mathrm T}\boldsymbol W^{1/2}\boldsymbol C_{\mathrm{obs}}\boldsymbol W^{1/2}\boldsymbol U_\gamma\), where \(\boldsymbol C_{\mathrm{obs}}=\operatorname{diag}(\sigma_{\mathrm{obs},p}^{\,2})\) is the diagonal matrix of the timing-error variances. A tested value of \(\lambda\) multiplies the \(i\)th component of the unregularized estimate by \(f_i=\gamma_i^2/(\gamma_i^2+\lambda)\). With \(\boldsymbol D_\lambda=\operatorname{diag}\bigl((f_i^2-2f_i)/\gamma_i^2\bigr)\),
\begin{equation}
\widehat\Delta(\lambda)=\boldsymbol y^{\mathrm T}\boldsymbol D_\lambda\boldsymbol y+2\sum_{i=1}^{r}\frac{f_i\,(\boldsymbol C_y)_{ii}}{\gamma_i^2}
\label{eq:riskdiff}
\end{equation}
estimates the change in the expected squared error of the estimated coefficients relative to the prior. Under the linear Gaussian model, the estimate is unbiased \cite{S81,EL09}. The error is measured against the coefficients \(\mathrm E[y_i]/\gamma_i\) along the columns of \(\boldsymbol Q\), the coefficients that reproduce the noise-free projected data. The variance of \(\widehat\Delta(\lambda)\) in \eqref{eq:riskdiff} is estimated as \(\widehat V(\lambda)=\max\{4\,\boldsymbol y^{\mathrm T}\boldsymbol D_\lambda\boldsymbol C_y\boldsymbol D_\lambda\boldsymbol y-2T_\lambda,\;2T_\lambda\}\), with the trace \(T_\lambda=\operatorname{tr}[(\boldsymbol D_\lambda\boldsymbol C_y)^2]\). The selected \(\lambda\) minimizes the variance-penalized score
\begin{equation}
H(\lambda)=\widehat\Delta(\lambda)+1.645\sqrt{\widehat V(\lambda)}
\label{eq:score}
\end{equation}
over tested values spaced logarithmically from \(\gamma_r^2/100\) to \(100\gamma_1^2\), with at least four values per decade.

The penalty factor 1.645 in \eqref{eq:score} is the one-sided 95\% quantile of the standard normal distribution. A penalty added to this unbiased estimate also stabilizes the selection in regularization by projection \cite{CG06} and in spectral regularization \cite{M10}.

The value \(\lambda=\infty\) is also tested. It gives \(H=0\) and leaves the field at the prior. A finite \(\lambda\) is thus selected only when its estimated error reduction exceeds 1.645 times its estimated standard deviation. The regularization therefore adapts to the information in each data set. No setting is tuned for each data set. The penalty factor and the rule that sets the tested values are the same for every data set.

\subsection{Bent-ray iteration with final ray retracing}\label{sec:ieee-ii-c}

When the rays bend, the field is estimated by iteration, and the estimate is kept only after the rays are retraced. At iteration \(k\), \mbox{Gauss--Newton} linearization \cite{K88} gives the undamped estimate \(\boldsymbol c_k^\star\), the minimizer of the linearized objective before any shortening of the step:
\begin{equation}
\boldsymbol c_k^\star=\underset{\boldsymbol c}{\operatorname{arg\,min}}\Bigl\{
\bigl\|\boldsymbol W_k^{1/2}[\boldsymbol r_k-\boldsymbol J_k
(\boldsymbol\zeta_{\mathrm{prior}}+\boldsymbol V_r\boldsymbol c-\boldsymbol\zeta_k)]\bigr\|_2^2
+\lambda\|\boldsymbol c\|_2^2\Bigr\}.
\label{eq:4}
\end{equation}

Here, \(\boldsymbol{\zeta}_k\) is the current normalized parameter vector, \(\boldsymbol r_k\) the measured-minus-predicted residual, \(\boldsymbol J_k\) the travel-time Jacobian evaluated there, \(\boldsymbol W_k\) the diagonal matrix of the weights in \eqref{eq:3}, and \(\lambda\) the value selected at the prior field.

The iteration proceeds in outer steps. Each outer step keeps a fixed path set, the paths usable at the current estimate when the step begins (Section~\ref{sec:ieee-ii-a}). Within an outer step, \mbox{Gauss--Newton} updates continue until the parameter increment becomes negligible or until
\begin{equation}
\Delta\Phi_k^{\mathrm{pred}}
<
2\sum_{p\in\mathcal A_k}
\frac{
|r_{p,k}|\,\bar u_p
}{
\sigma_{\mathrm{obs},p}^{\,2}+\bar u_p^{\,2}
}.
\label{eq:5}
\end{equation}

Here, \(\Delta\Phi_k^{\mathrm{pred}}\) is the decrease in the regularized linearized objective from the current field to the undamped estimate in \eqref{eq:4}, \(\mathcal A_k\) is the path set at iteration \(k\), and \(r_{p,k}\) is the residual for pair \(p\). The right-hand side of \eqref{eq:5} estimates the first-order effect of forward numerical errors on the weighted data misfit, so the updates stop when the predicted decrease is smaller than this effect. An outer step also ends when the rays of some paths cannot be calculated, and these paths are removed from the path set.

The proposed rule (Section~\ref{sec:ieee-ii-b}) selects \(\lambda\) once, from the linearization at the prior field with the paths usable there. This value is held for every \mbox{Gauss--Newton} update and every stopping test, including those on the retraced rays, while the rays, the Jacobian and the path set change. If \(\lambda=\infty\) is selected, the inversion ends at the prior field. For a linear problem, as in the straight-ray tests, the rule gives the estimate directly.

When the updates of an outer step meet the stopping rules, the rays of all observed paths are retraced at the estimate, with all path checks of Section~\ref{sec:ieee-ii-a}. The estimate is kept when the retraced rays change neither the paths used nor the outcome of the stopping tests. This final ray retracing thus tests the estimate against its own rays. If the estimate is not kept, the outer iteration continues from this estimate with the newly usable paths. The iteration allows at most three such retracings, 12 outer steps per retracing and 24 \mbox{Gauss--Newton} updates per outer step. An inversion whose third retracing still changes the paths or the stopping outcome, or whose updates do not meet the stopping rules within 12 outer steps, ends unresolved. An inversion that stops for another reason, such as reaching the update limit or losing too many paths, ends not converged. Inversions that end unresolved or not converged give no field estimate.

\subsection{Change-point pooling}
\label{sec:segpool}

For a sequence of \(K\) acquisitions of the same specimen, change-point pooling first detects the acquisitions between which the field changed (the change points). It then pools the acquisitions of each detected segment and inverts each segment once with the proposed rule.

The change statistic compares the mean travel times before and after a possible split of the sequence, on the paths observed in all \(K\) acquisitions. The sequence is split where the statistic is largest, provided it exceeds a threshold. Let \(\mathcal R_c\) contain the paths observed in all \(K\) acquisitions, and \(\boldsymbol J_{0,c}\) the rows of \(\boldsymbol J_0\) for these paths. Let \(\boldsymbol V_c\) be the basis that criterion~\eqref{eq:2} retains for \(\boldsymbol J_{0,c}\), and \(\boldsymbol U_c\) an orthonormal basis, with \(q\) columns, of the range of \(\boldsymbol J_{0,c}\boldsymbol V_c\). Projection onto \(\boldsymbol U_c\) keeps only the travel-time changes that a change of the field within the span of \(\boldsymbol V_c\) can produce. For acquisitions \(j_1,\ldots,j_2\) and a split after acquisition \(\tau\) (\(j_1\le\tau<j_2\)), let \(\bar{\boldsymbol t}_{\mathrm a}\) and \(\bar{\boldsymbol t}_{\mathrm b}\) be the mean travel times on \(\mathcal R_c\) over the \(n_{\mathrm a}=\tau-j_1+1\) acquisitions before the split and the \(n_{\mathrm b}=j_2-\tau\) acquisitions after it. With a timing-error standard deviation \(\sigma_{\mathrm{obs}}\) common to the paths, the change statistic is
\begin{equation}
G(\tau)=\frac{n_{\mathrm a}n_{\mathrm b}}{n_{\mathrm a}+n_{\mathrm b}}\,
\frac{\|\boldsymbol U_c^{\mathrm T}(\bar{\boldsymbol t}_{\mathrm a}-\bar{\boldsymbol t}_{\mathrm b})\|_2^2}{\sigma_{\mathrm{obs}}^2}.
\label{eq:split}
\end{equation}
If the field does not change, the true travel times cancel in \(\bar{\boldsymbol t}_{\mathrm a}-\bar{\boldsymbol t}_{\mathrm b}\), so for independent Gaussian timing errors \(G(\tau)\) follows a chi-square distribution with \(q\) degrees of freedom, whether the rays are straight or bent. Binary segmentation \cite{T20} splits the sequence at the \(\tau\) with the largest \(G(\tau)\) if this value exceeds the threshold \(h\), and repeats on each part until no split exceeds \(h\). The threshold \(h\) is the 95.45\% quantile of \(\max_\tau G(\tau)\) over simulated sequences without change, so it targets a false-alarm rate of 4.55\%.

The timing-error standard deviations can differ between the paths, as they did in the laboratory tests (Section~\ref{sec:labinversion}). The travel times on \(\mathcal R_c\) and the rows of \(\boldsymbol J_{0,c}\boldsymbol V_c\) are then divided by the standard deviation of their path before \(\boldsymbol U_c\) is formed, and \(\sigma_{\mathrm{obs}}\) is set to 1 in \eqref{eq:split} and \eqref{eq:lambda}. If the field does not change, \(G(\tau)\) again follows a chi-square distribution with \(q\) degrees of freedom, and \(h\) is unchanged.

The acquisitions of a detected segment, the pooled segment, share one field. For each path, the travel times are averaged over the \(n_p\) acquisitions of the segment that observe the path. The proposed rule estimates the field of the segment from these averages with the estimation subspace, weights of \eqref{eq:3} and tested values of \(\lambda\) of a single acquisition, and with the timing-error variances in \(\boldsymbol C_{\mathrm{obs}}\) divided by \(n_p\). Each acquisition receives the field of its segment, the change between consecutive segments is the difference of their fields, and no temporal penalty acts across a detected boundary.

The detection rate of a specified change can be predicted before the measurements. For a change \(\Delta\boldsymbol t\) of the travel times on \(\mathcal R_c\) at the boundary between two segments, and for independent Gaussian timing errors, \(G\) at that boundary follows a noncentral chi-square distribution with \(q\) degrees of freedom. Its noncentrality parameter is
\begin{equation}
\kappa=\frac{n_{\mathrm a}n_{\mathrm b}}{n_{\mathrm a}+n_{\mathrm b}}\,
\frac{\|\boldsymbol U_c^{\mathrm T}\Delta\boldsymbol t\|_2^2}{\sigma_{\mathrm{obs}}^2}.
\label{eq:lambda}
\end{equation}
This noncentrality parameter is computed from the array, the expected change, the segment lengths and the timing-error standard deviation before any data are acquired. It describes \(G\) at the true split only, whereas the scan compares \(G\) over all splits, so the detection rate also depends on the whole sequence of means, including where the change occurs. The detection rate is therefore computed by simulating statistic \eqref{eq:split} with binary segmentation on sequences whose means contain the change \(\Delta\boldsymbol t\) of \eqref{eq:lambda} at the specified acquisition (Section~\ref{sec:timelapse}).

\section{Numerical tests}
\label{sec:results}

The numerical tests in this section cover adaptive regularization of single acquisitions, change-point pooling of monitoring sequences, the forward calculation and the bent-ray iteration. Section~\ref{sec:numdesign} describes their design, and Sections~\ref{sec:recon}--\ref{sec:conv} report their results.

\subsection{Test design}
\label{sec:numdesign}

Known slowness fields give the reference values of the reconstruction error \cite{R4}, and generated timing errors make the tests independent of arrival picking and transducer response. Table~\ref{tab:design} lists the four groups of numerical tests. Their fields contain faster and slower regions, sharp axial transitions, layers and moving fronts, the conditions that the method is designed to resolve. The slower and faster regions represent zones of local dilation and contraction under loading, and the moving front represents a solidification front advancing through a curing specimen.

\begin{table}[pos=!hb]
\caption{Numerical tests and evaluation measures.}
\label{tab:design}
\centering
\footnotesize
\setlength{\tabcolsep}{4pt}
\renewcommand{\arraystretch}{1.15}
\begin{tabularx}{\textwidth}{@{}>{\raggedright\arraybackslash}p{0.154\textwidth}>{\raggedright\arraybackslash\everypar{\hangindent=0.8em\hangafter=1\relax}}p{0.248\textwidth}>{\raggedright\arraybackslash\everypar{\hangindent=0.8em\hangafter=1\relax}}X>{\raggedright\arraybackslash\everypar{\hangindent=0.8em\hangafter=1\relax}}p{0.235\textwidth}@{}}
\toprule
Test & Reference or comparison & Cases & Evaluation\\
\midrule
Adaptive regularization\newline (Section~\ref{sec:recon}) & Proposed rule\par Six conventional methods\par Best conventional method of each condition & 16 nonuniform fields and 1 uniform field \ensuremath{\times} 2 timing-error levels\par 6 three-layer fields \ensuremath{\times} 2 timing-error levels\par At least 10\,000 data sets per condition & RMS full-field error relative to the best conventional method and to the prior field\par Percentage of data sets with errors above the prior field\\
\addlinespace[4pt]
Change-point pooling\newline (Sections~\ref{sec:timelapse} and~\ref{sec:timelapse-est}) & Change-point pooling\par Full-parameter and subspace joint inversion\par Single-acquisition inversion and differencing of its fields\par Pooled baselines & Step, gradual and moving-front changes\par \(K=4\), 8, 16 and 32 acquisitions, fixed and changing paths\par 2000 straight-ray sequences per condition\par Separate no-change sequences for the thresholds and false-alarm rates & False-alarm and detection rates\par Change error\par Stable-segment error\par Front height\\
\addlinespace[4pt]
Forward accuracy\newline (Section~\ref{sec:fwd}) & Analytical references\par Straight and bent rays\par Numerical-error estimates & 94 analytical-reference calculations\par 336 closed-form curved-path comparisons\par 2366 bent-ray calculations (13 fields, 91~pairs, both directions) & Reference error\par Straight--bent travel-time difference\par Numerical-error estimates\\
\addlinespace[4pt]
Bent-ray iteration\newline (Section~\ref{sec:conv}) & Change-point pooling, subspace and full-parameter joint inversion & Component tests on constructed problems\par 12 monitoring sequences (\(K=4\), 100~ns) & Outcome of the final ray retracing\par Change and stable-segment error\par Front height\\
\bottomrule
\end{tabularx}
\end{table}

\subsubsection{Specimen, parameterization and timing errors}\label{sec:specimen}
\begin{figure}[pos=!ht]
\centering
\includegraphics{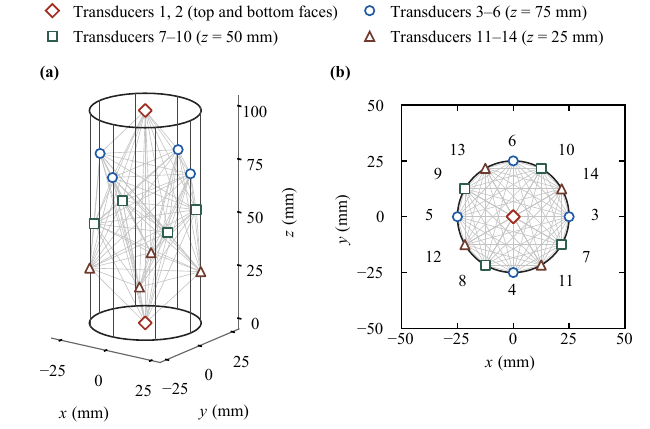}
\caption{Transducer array: (a) perspective; (b) plan. Grey lines connect all 91 transducer pairs, of which the 35 retained by path screening are used (Section~\ref{sec:specimen}).}
\label{fig:1}
\end{figure}

The numerical specimen, a cylinder of radius \mbox{\(R=25\)~mm} and height \mbox{100~mm}, has the dimensions and the transducer array of the laboratory setup. The array has two end-face centres and three wall rings of four positions, which give axial, transverse and oblique paths (Fig.~\ref{fig:1}). The radial--angular functions are \(1-\rho\), \(\rho\), \(4\rho(1-\rho)\cos\theta\), \(\rho^2\cos\theta\), \(4\rho(1-\rho)\sin\theta\) and \(\rho^2\sin\theta\), with normalized radius \(\rho=\sqrt{x^2+y^2}/R\) and azimuth \(\theta\). Their products with five piecewise-linear axial functions centred at \(\xi=z/(100~\mathrm{mm})=0,1/4,1/2,3/4,1\) form the 30 basis functions of \eqref{eq:1}. The reference slowness and the prior field correspond to a uniform velocity of 1400~m/s.

The numerical tolerance \(b_T\) was 2.275~ns. Path screening in a reference field with a faster central region retained 35 of the 91 transducer pairs. More than half of the other pairs had two nearly equally fast rays, and the rest could not be predicted within \(b_T\). The screening uses only the array and the reference field. At the reference velocity, the travel times on these paths are 20.1--71.4~\upmicro s. Independent zero-mean Gaussian errors were added to these travel times, with a standard deviation of 1~\upmicro s or 100~ns. These two standard deviations, written \(\sigma\) in the figures, are the timing-error levels. Published laboratory precision and tomographic error estimates provide context for the two levels \cite{R3,R17}.

\subsubsection{Single-acquisition tests}
The single-acquisition tests used 16 nonuniform fields and one uniform field, with straight rays. Thirteen of the nonuniform fields are represented exactly by the 30 parameters. With \(B(\rho,\xi)=4\rho(1-\rho)\max(0,1-4|\xi-1/2|)\), the cosine, sine and rotated-cosine fields have relative slowness variations \(0.05B\cos\theta\), \(0.05B\sin\theta\) and \(0.05B\cos(\theta-\pi/4)\). Each has a slower and a faster region on opposite sides of the axis, with a peak of 5\% of \(s_0\). The scaled-cosine field multiplies the cosine field by 2.61619, which gives a peak of 13.1\%. These four fields, their variants with half and double amplitude, and the cosine field rotated by \(\pi/8\) are the 13 exactly represented fields. The other three nonuniform fields contain variations that the 30 parameters cannot represent exactly. The axial-step field, \(0.03\tanh[(z-60~\mathrm{mm})/(8~\mathrm{mm})]+0.02\rho\cos(\theta-\pi/3)\), has a step of 6\% of \(s_0\). The sharp-step field, \(0.03\tanh[(z-45~\mathrm{mm})/(4~\mathrm{mm})]+0.02\rho\cos(\theta-\pi/5)\), has a sharper step. The third is the axisymmetric central-peak field, \(0.05(1-\rho)\max(0,1-4|\xi-0.35|)\). The RMS variations of the 16 nonuniform fields are 0.53\%--5.52\% of \(s_0\).

The proposed rule was developed on the cosine, sine, rotated-cosine, scaled-cosine and axial-step fields. The other 12 fields were not used in its development, and all data sets in the tests use newly drawn timing errors.

The three-layer fields represent the layered laboratory specimens (Section~\ref{sec:labdesign}). Their relative slowness variation, the slowness variation divided by \(s_0\), is \(0.8c\) in a middle layer between \(z=40\) and 60~mm and \(-0.2c\) in the outer layers. The layer contrast \(c\) is \(\pm5\%\), \(\pm10\%\) or \(\pm20\%\), and a positive \(c\) gives a slower middle layer.

The proposed rule was compared with six conventional methods, all given the same travel times on the 35 paths and the uniform prior field. The 35 paths constrain 24 of the 30 parameter combinations, and criterion~\eqref{eq:2} with \(a=0.05\) kept all 24 at 100~ns and 22 at 1~\upmicro s. The first conventional method, labelled Prior field, leaves the prior field unchanged, which is Tikhonov regularization with \(\lambda\to\infty\). The comparison with the prior field therefore shows what updating gains. Three methods apply Tikhonov regularization \cite{C4,R8} over the 24 combinations, with \(\lambda\) selected by GCV \cite{R15}, by GCV with the option \(\lambda=\infty\) (the prior option), or by the discrepancy principle. The fifth is TSVD with the discrepancy principle. The sixth is the simultaneous iterative reconstruction technique (SIRT) \cite{R18,R19,R20,T5} with relaxation parameter \(\omega=0.5\), started from the prior field and stopped by the discrepancy principle or after 500 iterations.

Tikhonov regularization and TSVD used the observation weights of the proposed rule. A condition is one field at one timing-error level. In each condition, the best conventional method is the one with the lowest RMS full-field error, which can be identified only with knowledge of the true field. To separate the effect of the estimation subspace from that of the parameter choice, Tikhonov regularization with GCV and with the discrepancy principle was also applied within the estimation subspace of the proposed rule.

In the uniform field, any change from the prior field is an error, so the percentage of data sets in which the proposed rule changed the field is given. Each condition used at least 10\,000 data sets shared by all methods.

\subsubsection{Monitoring tests}
Monitoring sequences had \(K=4\), 8, 16 or 32 acquisitions at each timing-error level. In the step-change sequence, the first \(K/2\) acquisitions used the scaled-cosine field and the others the sine field scaled by the same factor. The change was a spatial RMS slowness change of 3.90\% of \(s_0\). In the gradual sequence, used with fixed paths only, this change was divided equally among the \(K-1\) intervals between acquisitions. The no-change control kept the scaled-cosine field throughout. In the moving-front sequence, the step of the axial-step field was centred at a front height \(z_j\) rising from 45 to 75~mm in 10-mm steps, and the control kept \(z_j=45\)~mm. The four moving-front acquisitions were simulated at 100~ns.

Two path conditions were tested, both with straight rays. With fixed paths, every acquisition used the same 35 paths. With changing paths, each acquisition used the paths usable in its own field. The two fields of the step change had 28 and 31 usable paths, 24 of them in both. In the no-change control with changing paths, the path set switched at the same acquisition as in the step change. The step-change and no-change sequences form 16 conditions: four values of \(K\), two timing-error levels, and fixed or changing paths.

Change-point pooling (Section~\ref{sec:segpool}) was compared with full-parameter and subspace joint inversion and with pooled baselines. It was also compared with differencing of fields reconstructed independently by the proposed rule. In the moving-front test, the differenced fields came from independent inversions with GCV and the L-curve. Joint inversion penalizes differences between adjacent fields of the \(K\) acquisitions, indexed by \(j\), as in space--time regularization \cite{R16,LIT15}:
\begin{equation}
\Phi_{\mathrm{joint}}
=
\sum_{j=1}^{K}
\Phi_{\lambda_{\mathrm{s},j}}^{(j)}(\boldsymbol c_j)
+
\lambda_{\mathrm{t}}
\sum_{j=1}^{K-1}
\|\boldsymbol{\zeta}_{j+1}-\boldsymbol{\zeta}_j\|_2^2.
\label{eq:6}
\end{equation}

Here, the \(j\)th term is \eqref{eq:3} for acquisition \(j\) with spatial regularization parameter \(\lambda_{\mathrm{s},j}\), and \(\boldsymbol c_j\) represents \(\boldsymbol{\zeta}_j\) in the subspace of acquisition \(j\). Temporal differences use the normalized parameters, which are common to all acquisitions, and \(\lambda_{\mathrm{t}}\geq0\) controls coupling strength. In \eqref{eq:6}, subspace joint inversion fixes the basis of each acquisition by criterion~\eqref{eq:2}, and full-parameter joint inversion uses all 30 parameters. Both select the spatial and temporal parameters from the choices of GCV and the L-curve.

The pooled baselines apply seven conventional methods to the averaged travel times of each detected segment: SIRT with \(\omega=0.25\), 0.5 and 1.0, Tikhonov regularization with GCV, the discrepancy principle or the L-curve, and TSVD with the discrepancy principle. The best of the seven methods in each condition and true stable interval is selected with knowledge of the true field.

\looseness=1\relax Each condition used 2000 sequences shared by all approaches. Joint inversion and differencing detected a change when the largest difference norm between adjacent fields exceeded its 95.45\% quantile in 2000 separate no-change sequences. At \(K=16\), the change error of change-point pooling is compared with that of the better joint inversion. Its stable-segment error is compared with two references. Single-acquisition inversion, the proposed rule applied to each acquisition, shows what pooling the acquisitions gains. The best pooled baseline shows how close the proposed rule comes to the best conventional method on the same pooled data.

The split scan of change-point pooling was also applied to the fields fitted by joint inversion. This coefficient scan applies statistic \eqref{eq:split} to the coefficient series of the inverted fields. It uses the Euclidean norm of the coefficient differences. Its threshold is the empirical 95.45\% quantile of the largest split statistic in 2000 no-change calibration sequences of the condition. Change-point pooling scans the projected travel times on the paths observed in all acquisitions, 35 with fixed paths and 24 with changing paths. The coefficient scans use fields fitted to the paths observed in each acquisition.

Detection under bent rays was predicted without inversion, for the step change and the moving front at both levels. Statistic \eqref{eq:split} was simulated 20\,000 times per condition, with the bent-ray travel times of the true fields as means. The prediction used the paths usable (Section~\ref{sec:ieee-ii-a}) in every true field of the sequence.

\subsubsection{Bent-ray tests}

Forward calculations were checked against 94 analytical references with straight or piecewise-straight paths, which cover uniform media, axial propagation through slowness gradients and two-layer refraction. Two axial-gradient fields, whose slowness varies linearly with height, provide closed-form references for curved rays.

The bent-ray tests compare change-point pooling with joint inversion when the rays bend. Component tests on constructed problems checked each step of the iteration, including whether the final ray retracing detects a later arrival. The monitoring study used 12 sequences of four acquisitions at 100~ns: four step-change, four no-change and four moving-front sequences. Change-point pooling used the detector and pooling of the straight-ray tests and inverted each detected segment with the bent-ray iteration. Its detector used the paths observed in all four acquisitions of a sequence.

Both joint inversions were applied to all 12 sequences. Field errors were computed from the segment estimates kept after the final ray retracing and from the joint inversions that produced complete fields.

\subsubsection{Evaluation measures}
Full-field error is the spatial RMS difference between reconstructed and true slowness divided by \(s_0\). It includes the part of the true field outside the span of the 30 parameters, and for the uniform prior field it equals the RMS variation of the true field. The RMS error of a method is taken over the data sets of a condition. The change error of a sequence is \(\|(\widehat{\boldsymbol{\zeta}}_K-\widehat{\boldsymbol{\zeta}}_1)-(\boldsymbol{\zeta}_K-\boldsymbol{\zeta}_1)\|_2\), where the hat marks estimates. The stable-segment error is the Euclidean norm of the coefficient error \(\widehat{\boldsymbol{\zeta}}_j-\boldsymbol{\zeta}_j\), taken as an RMS over the acquisitions of each true stable interval. Both errors are RMS values over sequences and include missed, extra and misplaced detections. The front height is the lowest height at which the normalized slowness at the centres of the five axial functions rises above the mean of its values at the two end faces. Its error is the mean absolute difference from \(z_j\) over the acquisitions in which a front height is found.

One-sided 95\% upper bounds of percentages are Clopper--Pearson bounds \cite{CP34}. Those of RMS ratios are the 95th percentiles of the ratios in 10\,000 paired bootstrap resamples \cite{E79} of the data sets. Monitoring ratios carry two-sided 95\% bootstrap intervals over whole sequences, and rates carry two-sided Clopper--Pearson intervals. For the bent-ray monitoring sequences, rates are counts with two-sided 95\% Clopper--Pearson intervals, given beside the values of the individual sequences. For the moving front, the errors of these sequences are measured against the projection of the true field onto the 30 basis functions.

\subsection{Adaptive regularization}
\label{sec:recon}

\begin{figure}[pos=!ht]
\centering
\includegraphics[width=\textwidth]{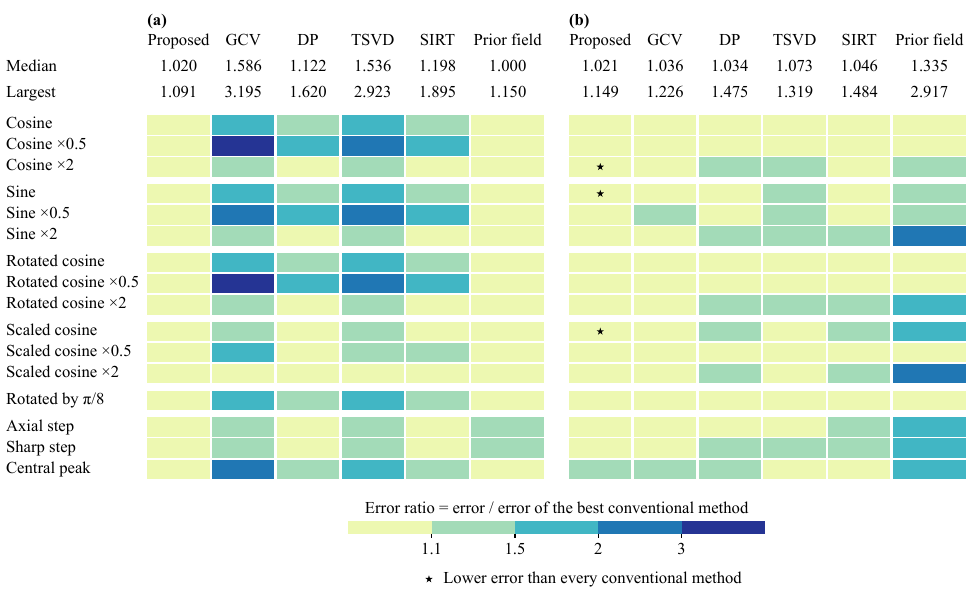}
\caption{RMS full-field error ratios for 16 fields at two timing-error standard deviations: (a) \(1\)~\upmicro s; (b) 100~ns. Each ratio divides the RMS error of a method by that of the best conventional method of the same condition, which can be identified only with the true field. The Median and Largest rows are taken over the 16 fields of each panel. GCV and DP: Tikhonov regularization with GCV and with the discrepancy principle. TSVD: truncated SVD with the discrepancy principle. SIRT: simultaneous iterative reconstruction technique.}
\label{fig:comparison}
\end{figure}

The RMS full-field error of the proposed rule stayed close to that of the best conventional method. Fig.~\ref{fig:comparison} divides the error of each method by that of this method.
The best conventional method may be GCV with the prior option, which Fig.~\ref{fig:comparison} does not show as a column. Over the 32 conditions, the 16 nonuniform fields at both timing-error levels, the proposed rule had a median ratio of 1.020 and a largest ratio of 1.149. The one-sided 95\% bootstrap upper bound of each ratio exceeded the ratio by at most 0.034. The rule selected the regularization parameter from the travel times of each data set, without knowledge of the true field. Twenty-two of the 32 conditions use fields that were not used in the rule's development, including the condition with the largest ratio.

Over the same conditions, the conventional methods had median ratios of 1.029--1.147, all above that of the proposed rule. Their largest ratios ranged from 1.620 (Tikhonov regularization with the discrepancy principle) to 3.195 (Tikhonov regularization with GCV, with or without the prior option).

Which conventional method was best depended on the timing-error level, and the proposed rule followed the better choice at each level. At \(\sigma=1\)~\upmicro s, the prior field was the best conventional method in 13 of the 16 fields (Fig.~\ref{fig:comparison}(a)). The proposed rule kept the prior field in 91.5\%--98.9\% of the data sets of each exactly represented field.

In the other three fields at 1~\upmicro s, the axial step, the sharp step and the doubled scaled cosine, Tikhonov regularization with the discrepancy principle or SIRT was best. There the error of the proposed rule was 2.0\%--9.1\% above that of the best conventional method.

At \(\sigma=100\)~ns, the prior field had the largest ratio of all methods. The proposed rule updated the field in every data set of the fields whose RMS variation was at least 2.1\% of \(s_0\).

Restricting the conventional methods to the estimation subspace of the proposed rule did not bring their largest ratios close to that of the proposed rule. Within this subspace, Tikhonov regularization with GCV or the discrepancy principle reached largest ratios of 2.252 and 1.558.

Without the variance penalty in \eqref{eq:score}, the largest ratios of the proposed rule rose. Over the 16 fields of Fig.~\ref{fig:comparison} at each level, its largest ratios were then 5.825 at \(\sigma=1\)~\upmicro s and 1.811 at \(\sigma=100\)~ns, against 1.091 and 1.149 with the penalty. Its RMS error was higher than with the penalty in all 16 fields at 1~\upmicro s and lower in 5 of the 16 at 100~ns.

\begin{figure}[pos=!ht]
\centering
\includegraphics[width=\textwidth]{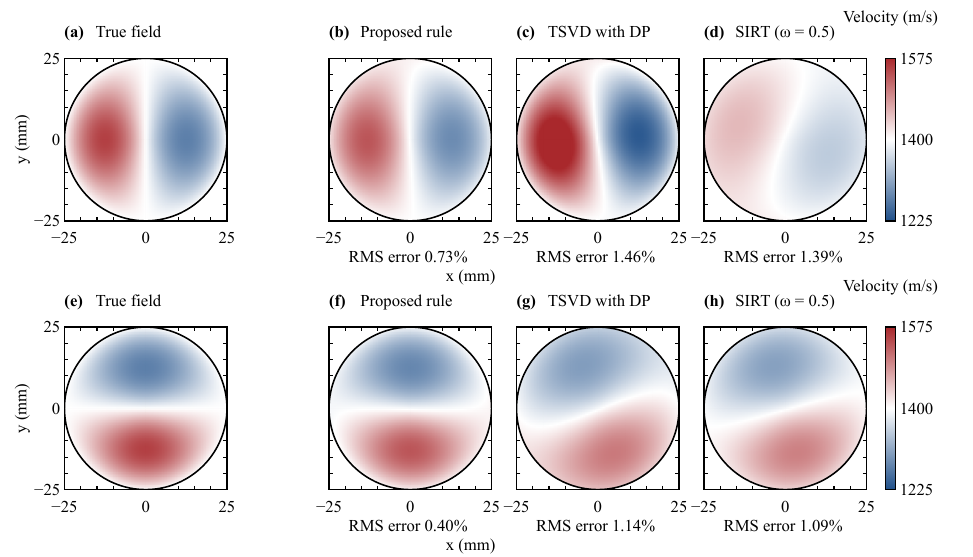}
\caption{Velocity sections at \(z=50\)~mm for two 100~ns data sets, doubled cosine (a)--(d) and doubled sine (e)--(h): (a), (e) true sections; (b), (f) proposed rule; (c), (g) TSVD with DP; (d), (h) SIRT. Abbreviations as in Fig.~\ref{fig:comparison}, and \(\omega\) is the relaxation parameter of SIRT. White marks the prior velocity, and colours clip at the scale ends. RMS errors are slowness errors over the whole specimen, as percentages of the reference slowness \(s_0\).}
\label{fig:single}
\end{figure}

Fig.~\ref{fig:single} shows one data set of the doubled cosine field and one of the doubled sine field, both at 100~ns. Each was chosen among the data sets of its condition in which the proposed rule reproduced the true section at \(z=50\)~mm closely and the two conventional methods shown did not. The proposed rule updated the field in both data sets and had the lowest error of the three methods shown.

Updates rarely moved the estimate farther from the true field than the prior field. At 1~\upmicro s, the error of the proposed rule exceeded that of the prior field in at most 1.3\% of the data sets of each of the 16 nonuniform fields and the uniform field. In the uniform field, the rule changed the field in 1.1\% of the data sets at 1~\upmicro s and 1.4\% at 100~ns.

On the three-layer fields, the ratio of the proposed rule to the best conventional method was 0.991--1.077, except at the largest contrast at 100~ns. At \(|c|=20\%\) and 100~ns, the ratios were 1.131 and 1.134.

\subsection{Change-point pooling}
\subsubsection{Change detection}
\label{sec:timelapse}

Change-point pooling kept its false-alarm rate close to the calibrated 4.55\% in all 16 no-change conditions at the assumed timing-error standard deviation. Its false-alarm rate was 4.2\%--4.9\% (Table~\ref{tab:criteria}). The largest rate, 2472 of 50\,000 (4.9\%), had a one-sided 95\% upper bound of 5.1\%.

\begin{figure}[pos=!ht]
\centering
\includegraphics[width=\textwidth]{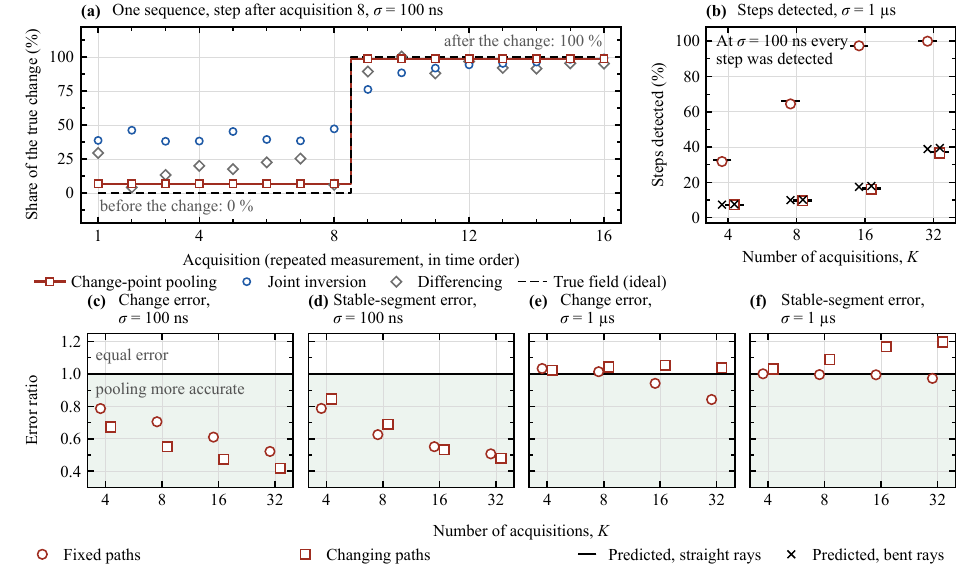}
\caption{Step-change monitoring: (a) true-change share, fixed paths at 100~ns; (b) step detection at \(1\)~\upmicro s; (c) change error, 100~ns; (d) stable-segment error, 100~ns; (e) change error, \(1\)~\upmicro s; (f) stable-segment error, \(1\)~\upmicro s. Error ratios divide the RMS error of change-point pooling by that of the better joint inversion in (c) and (e) and of single-acquisition inversion in (d) and (f). (d) and (f) show, for each condition, the larger of the ratios of the two true stable intervals. (b) also shows the bent-ray predictions of Section~\ref{sec:conv}. Markers in (b)--(f) are offset about each \(K\).}
\label{fig:monitor}
\end{figure}

The predicted detection rates differed from the observed ones by at most 1.7 percentage points at 1~\upmicro s (Fig.~\ref{fig:monitor}(b)). At 100~ns, every step was detected. At 1~\upmicro s, the detection rate rose from 31.8\% to 100\% with fixed paths and from 7.3\% to 36.6\% with changing paths as \(K\) increased from 4 to 32.

At 1~\upmicro s, joint inversion and differencing with their own detectors detected far fewer steps than change-point pooling. A step sequence counted as detected when a method placed at least one change point in it. At 1~\upmicro s with fixed paths and \(K=16\), change-point pooling detected the step in 97.4\% of the sequences (Fig.~\ref{fig:monitor}(b)). Subspace joint inversion detected it in 7.0\%, full-parameter joint inversion in 7.2\% and differencing with the proposed rule in 13.1\%. Across the 16 monitoring conditions, the detectors of these three methods had false-alarm rates of 3.4\%--5.9\%.

At 1~\upmicro s, the split scan of change-point pooling, applied to the fitted fields, raised the detection rates of joint inversion, which stayed below the rate of change-point pooling with fixed paths at every \(K\) tested. At 1~\upmicro s with fixed paths and \(K=16\), subspace and full-parameter joint inversion with this scan detected the step in 59.9\% and 60.6\% of the sequences.

With changing paths at 1~\upmicro s, the joint inversions with the same split scan detected the step more often than change-point pooling at every \(K\) tested. These scans use the paths of each acquisition, whereas change-point pooling uses only the 24 paths observed in all acquisitions. At \(K=16\), subspace and full-parameter joint inversion detected 37.5\% and 35.1\% of the steps, against 16.0\% for change-point pooling. At \(K=32\), they detected 94.2\% and 89.3\%.

\begin{table}[pos=!ht]
\caption{Monitoring results at \(K=16\). Error ratios divide the RMS error of change-point pooling by that of the comparison named in the row, over 2000 sequences, with two-sided 95\% bootstrap intervals in brackets. A ratio below 1 means that change-point pooling had the lower error. Joint: better of the subspace and full-parameter joint inversions. Single: single-acquisition inversion. Best pooled: best pooled baseline. Intervals 1 and 2 are the true stable intervals before and after the step, and a dash marks a quantity that is not interval-specific. False-alarm rates use 50\,000 no-change sequences in each of the eight conditions of a timing-error level.}
\label{tab:criteria}
\centering
\footnotesize
\renewcommand{\arraystretch}{1.2}
\begin{tabular*}{\tblwidth}{@{}LCCCC@{}}
\toprule[0.75pt]
 & & & \multicolumn{2}{c@{}}{Timing-error standard deviation}\\
\cmidrule(l){4-5}
Ratio or rate & Paths & Interval & 100~ns & 1~\upmicro s\\
\midrule[0.5pt]
Change error vs.\ joint & fixed & -- & 0.6104 [0.6020, 0.6192] & 0.9417 [0.9376, 0.9462]\\
 & changing & -- & 0.4733 [0.4699, 0.4769] & 1.0542 [1.0508, 1.0578]\\
Stable-segment error vs.\ single & fixed & 1 & 0.5516 [0.5490, 0.5542] & 0.9946 [0.9903, 0.9987]\\
 & fixed & 2 & 0.4687 [0.4644, 0.4731] & 0.8143 [0.8094, 0.8192]\\
 & changing & 1 & 0.5032 [0.5003, 0.5062] & 1.1680 [1.1615, 1.1742]\\
 & changing & 2 & 0.5332 [0.5280, 0.5383] & 0.7405 [0.7345, 0.7465]\\
Stable-segment error vs.\ best pooled & fixed & 1 & 1.0065 [1.0040, 1.0090] & 1.0351 [1.0322, 1.0386]\\
 & fixed & 2 & 1.0289 [1.0179, 1.0401] & 1.0102 [1.0060, 1.0144]\\
 & changing & 1 & 1.0034 [1.0023, 1.0047] & 1.0610 [1.0575, 1.0645]\\
 & changing & 2 & 1.1552 [1.1432, 1.1670] & 0.9522 [0.9459, 0.9583]\\
False-alarm rate & all & -- & 4.2\%--4.9\% & 4.4\%--4.7\%\\
\bottomrule[0.75pt]
\end{tabular*}
\end{table}

\subsubsection{Change and stable-field estimates}
\label{sec:timelapse-est}

At 100~ns and \(K=16\), change-point pooling estimated the change more accurately than joint inversion. The ratio of its RMS change error to that of the better joint inversion was 0.61 with fixed paths and 0.47 with changing paths (Fig.~\ref{fig:monitor}(c), Table~\ref{tab:criteria}). Change-point pooling kept the lower change error when the step came after acquisition 4 or 12, at 100~ns and \(K=16\). At 1~\upmicro s, the two methods estimated the change about equally well (Fig.~\ref{fig:monitor}(e)).

Change-point pooling divided each sequence into about two segments, whereas the joint-inversion fields jumped by more than the calibrated threshold within the true stable intervals. Counting a boundary wherever the jump between adjacent joint-inversion fields exceeded the calibrated threshold gave on average 14.387 segments with fixed paths, for both joint inversions.

In the example of Fig.~\ref{fig:monitor}(a), change-point pooling stayed close to both true levels and placed the step at the true boundary. The share of the true change in Fig.~\ref{fig:monitor}(a) is the component of the estimated change from the true pre-step field along the true change, divided by the length of the true change, in normalized parameters. Joint inversion already contained 38\%--47\% of the true change before the step and approached the second level gradually.

\begin{figure}[pos=!ht]
\centering
\includegraphics[width=\textwidth]{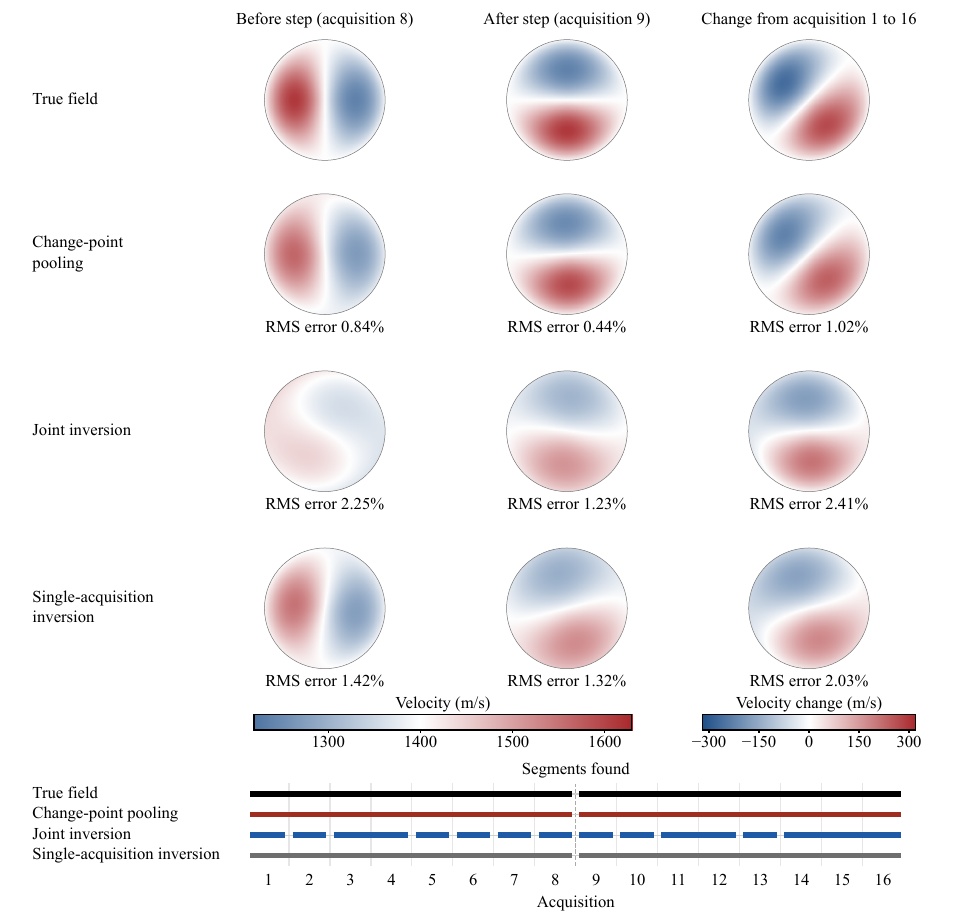}
\caption{Velocity sections at \(z=50\)~mm for the fixed-path, 100~ns sequence of Fig.~\ref{fig:monitor}(a). RMS errors are slowness errors over the whole specimen, as percentages of the reference slowness \(s_0\). In the bottom panel, a break in a bar marks a segment boundary, and the dashed line marks the true step. For single-acquisition inversion and joint inversion, a boundary is placed where adjacent fields differ by more than the calibrated threshold.}
\label{fig:monitor_images}
\end{figure}

In the same sequence, change-point pooling showed the pattern of each true field and of the true change in the sections at \(z=50\)~mm (Fig.~\ref{fig:monitor_images}). The subspace and full-parameter joint inversions gave the same fields in this sequence. At acquisition 8, joint inversion showed weaker variations than the true field, with a pattern turned part of the way towards the field after the step. Single-acquisition inversion showed weaker variations than the true field at acquisition 9 and in the change.

For gradual changes at 100~ns with fixed paths, the ratio of the change error of change-point pooling to that of the better joint inversion fell from 0.89 at \(K=4\) to 0.52 at \(K=32\). Change-point pooling represented the gradual change by more steps as acquisitions were added.

For the moving front, where the field changed at every acquisition, change-point pooling located the front less closely than joint inversion. It found four single-acquisition segments in 2000 of 2000 fixed-path sequences and 1999 of 2000 changing-path sequences. Its mean front-height error was 8.46~mm with fixed paths and 8.03~mm with changing paths. These values lay between those of joint inversion and of differencing with independent GCV and L-curve inversions.

At 100~ns and \(K=16\), change-point pooling estimated the stable fields more accurately than single-acquisition inversion. In all four true stable intervals, the ratio of its RMS stable-segment error to that of single-acquisition inversion was 0.47--0.55 (Fig.~\ref{fig:monitor}(d), Table~\ref{tab:criteria}). At 1~\upmicro s, the ratio exceeded 1 only in the first interval with changing paths (Fig.~\ref{fig:monitor}(f)).

Against the best pooled baselines, change-point pooling came close to the best conventional method but did not always match it. At 100~ns, the ratio was 1.003--1.029 in three of the four intervals and 1.155 in the second interval with changing paths.

Across all step-change conditions, change-point pooling had a smaller largest ratio to the best pooled baseline than any of the seven conventional methods. Thirty-two pairs of step-change condition and true stable interval were formed from two timing-error levels, fixed or changing paths, four values of \(K\) and two intervals. In each pair, the ratio of a method divides its RMS stable-segment error by the smallest of the seven pooled-baseline errors. The largest ratio of each method over the 32 pairs was then taken. It was 1.1858 for change-point pooling. For the seven conventional methods, it was 1.6546--3.2812.

\subsection{Bent-ray iteration}
\subsubsection{Forward accuracy and ray bending}
\label{sec:fwd}

Predicted travel times agreed with the analytical references in every calculation that met the numerical tolerance, except the two directions of one pair. For the 94 references, the largest absolute travel-time error was \(4.34\times10^{-19}\)~s, at round-off level. Of the 336 curved-path calculations that met the tolerance with rays inside the specimen, 334 agreed with the closed-form references within their numerical-error estimates, with a median difference of 0.29~ns. The other two followed the straight path, which is 1.78~\upmicro s slower than the closed-form ray.

Ray bending mattered where the velocity contrast was large. Bending changed the travel time by more than 100~ns on 93\%--94\% of the paths with predictions in the two axial-gradient fields, and by more than 1~\upmicro s on 49\%--50\%. The shares were 26\% and 9\% in the two-layer field and 1\% and 0\% in a cosine test field.

\subsubsection{Monitoring sequences}
\label{sec:conv}

Under bent rays, change-point pooling had a lower stable-segment error than both joint inversions in every true stable interval where it had estimates kept after the final ray retracing. These are the second halves of the four step-change sequences and the four no-change sequences (Table~\ref{tab:bentseq}). The first halves of the step-change sequences had no kept estimate.

Change-point pooling placed the step at the correct boundary in all four step-change sequences (4 of 4, two-sided 95\% Clopper--Pearson interval [39.8\%, 100\%]). It placed no boundary in the four no-change sequences (0 of 4 false alarms, [0\%, 60.2\%]). It split each moving-front sequence into four single-acquisition segments (4 of 4, [39.8\%, 100\%]).

Under bent rays, fewer paths were usable after screening. For the step change, 22 of the 35 paths were usable in both true fields. The predicted detection rate at 1~\upmicro s was then 7.4\%--39.5\% for \(K=4\)--32, close to the rates found with changing paths under straight rays (Fig.~\ref{fig:monitor}(b)), and at 100~ns every step was predicted to be detected. For the moving front, 34 of the 35 paths were usable in all four fields. At 100~ns, every simulated sequence was split after each acquisition, and at 1~\upmicro s the predicted detection rate was 35.2\%.

\begin{table}[pos=!ht]
\caption{Bent-ray monitoring sequences: detection, segments kept, stable-segment errors and front-height errors. Segments found: consecutive acquisitions pooled by change-point pooling. The true step lies between acquisitions 2 and 3. Segments kept: segments of the sequence whose estimates were kept after the final ray retracing. For each interval, the stable-segment error is the RMS over its acquisitions of the norm of the difference between estimated and true normalized parameters. The prior field has an error of 0.0276. The first halves of the step-change sequences are not listed because none of their segment estimates was kept. Front-height errors are mean absolute errors over the acquisitions where change-point pooling located the front. Moving-front sequences 1--4 had true front heights of 45, 55, 65 and 75~mm at acquisitions 1--4. The front heights located by change-point pooling were 15.1--37.2~mm.}
\label{tab:bentseq}
\centering
\footnotesize
\renewcommand{\arraystretch}{1.2}
\begin{tabular*}{\tblwidth}{@{}LCCCCCC@{}}
\toprule[0.75pt]
 & & & & \multicolumn{3}{c@{}}{Stable-segment error}\\
\cmidrule(l){5-7}
Interval & Sequence & \begin{tabular}[b]{@{}c@{}}Segments\\found\end{tabular} & \begin{tabular}[b]{@{}c@{}}Segments\\kept\end{tabular} & \begin{tabular}[b]{@{}c@{}}Change-point\\pooling\end{tabular} & \begin{tabular}[b]{@{}c@{}}Subspace joint\\inversion\end{tabular} & \begin{tabular}[b]{@{}c@{}}Full-parameter\\joint inversion\end{tabular}\\
\midrule[0.5pt]
Step change, second half & 1 & 1--2, 3--4 & 1 of 2 & 0.0171 & 0.0196 & 0.0208\\
 & 2 & 1--2, 3--4 & 1 of 2 & 0.0118 & 0.0201 & 0.0227\\
 & 3 & 1--2, 3--4 & 1 of 2 & 0.0140 & 0.0189 & 0.0190\\
 & 4 & 1--2, 3--4 & 1 of 2 & 0.0114 & 0.0183 & 0.0241\\
No change, whole sequence & 1 & 1--4 & 1 of 1 & 0.0172 & 0.0242 & 0.0265\\
 & 2 & 1--4 & 1 of 1 & 0.0130 & 0.0268 & 0.0268\\
 & 3 & 1--4 & 1 of 1 & 0.0218 & 0.0265 & 0.0267\\
 & 4 & 1--4 & 1 of 1 & 0.0137 & 0.0257 & 0.0257\\
\midrule[0.5pt]
 & & & & \multicolumn{3}{c@{}}{Front-height error (mm)}\\
\cmidrule(l){5-7}
Moving front & 1 & 1, 2, 3, 4 & 2 of 4 & 40.83 & 46.20 & 25.08\\
 & 2 & 1, 2, 3, 4 & 4 of 4 & 40.48 & 11.92 & \phantom{0}5.65\\
 & 3 & 1, 2, 3, 4 & 3 of 4 & 37.73 & 19.74 & 40.27\\
 & 4 & 1, 2, 3, 4 & 3 of 4 & 40.41 & 20.34 & \phantom{0}5.09\\
\bottomrule[0.75pt]
\end{tabular*}
\end{table}

In the component tests, the final ray retracing detected a known later arrival and excluded its path. Of the 28 pooled-segment inversions, 20 ended with an estimate kept after the final ray retracing, 5 ended unresolved and 3 did not converge. In the step-change, no-change and moving-front sequences, the estimates of 4 of 8, 4 of 4 and 12 of 16 pooled-segment inversions were kept, 71.4\% in total. Their two-sided 95\% Clopper--Pearson intervals are [15.7\%, 84.3\%], [39.8\%, 100\%], [47.6\%, 92.7\%] and [51.3\%, 86.8\%].

The estimates of all four second segments of the step-change sequences were kept, and all four first segments ended unresolved. In each of the three retracings of these first segments, the paths usable at the estimate differed from the paths used in the preceding updates.

The estimates kept for the moving-front sequences placed the front below the true front in all 12 acquisitions they covered, with a mean absolute error of 39.83~mm (Table~\ref{tab:bentseq}). The same front-height measure applied to the projection of the true field erred by \(-1.6\) to \(+4.2\)~mm, so the 30 basis functions can place the front within a few millimetres.

\section{Laboratory tests}
\label{sec:lab}

The numerical tests used known fields and simulated timing errors. This section applies the proposed rule to travel times measured on cured specimens, whose fields are unknown. The tests therefore rely on how the specimens were made: two layered specimens show whether the rule finds a middle layer at its known height, and two single-mix specimens show whether it produces a layer that is not there. The surface spalls of one single-mix specimen also test whether the rule finds the slower side next to the damage.

\subsection{Specimens and setup}
\label{sec:labdesign}

\begin{figure}[pos=!t]
\centering
\includegraphics{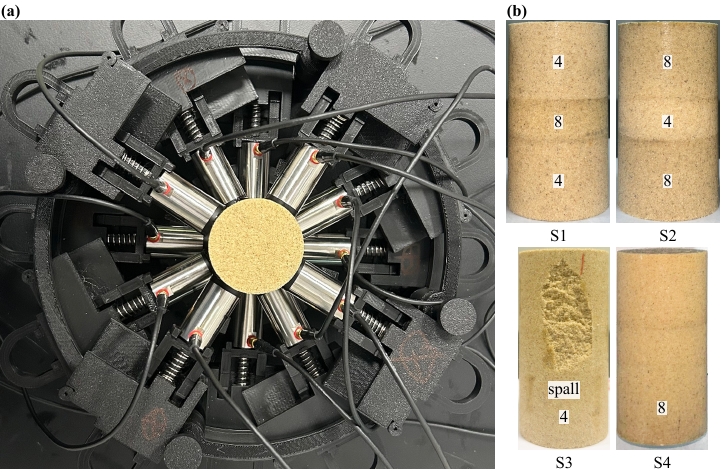}
\caption{Laboratory setup: (a) overhead view of the mounted specimen and fixture, whose 12 arms hold the side transducers at the azimuths of Fig.~\ref{fig:1}(b); (b) specimens S1--S4 with tung-oil contents (\%). The specimens are 50~mm in diameter and 100~mm high.}
\label{fig:lab_setup}
\end{figure}

The four cured specimens, S1--S4 (Fig.~\ref{fig:lab_setup}(b)), have the dimensions and the transducer array of the numerical tests (Section~\ref{sec:specimen}).

Specimens S1 and S2 have a 20-mm middle layer between \(z=40\) and 60~mm. S1 has 8\% tung oil in the middle layer and 4\% in the outer layers, and S2 has the reverse. The material with 8\% tung oil is the faster one (Section~\ref{sec:labinversion}), so S1 has a faster and S2 a slower middle layer. Specimens S3 and S4 are single-mix specimens, each made of one material, with 4\% and 8\% tung oil. S4 has no visible defects. S3 has two surface spalls (Fig.~\ref{fig:lab_setup}(b)). The large spall spans about \(z=40\)--95~mm between transducers 7 and 3 (Fig.~\ref{fig:1}), and each of these two transducers touches its edge slightly. The small spall spans about \(z=70\)--97~mm beside transducer 5 and touches no transducer. The specimens consist of standard silica sand with grain sizes of 0.063--0.3~mm and tung oil (Aladdin, Shanghai, China). The tung-oil content is the mass of tung oil relative to that of the sand. The specimens were compacted statically in five lifts in a mould to a density of 1.5~g/cm\textsuperscript{3} and fully cured by oven-drying at 105\,\textdegree C for 48~h.

A fixture (Fig.~\ref{fig:lab_setup}(a)) held 14 Vallen VS30-V transducers, with a nominal frequency band of 25--80~kHz, against the specimen at the positions of Fig.~\ref{fig:1}. One transducer was centred on each end face, and the other 12 were on the side at three heights. The transducers were connected to a Vallen AMSY-6 acquisition system. Each waveform was sampled at 0.4~\upmicro s intervals. The inversions use the 35 paths selected for this array in the numerical tests (Section~\ref{sec:specimen}).

Each transducer in turn emitted four pulses while the other 13 recorded the transmitted waveforms, so every pair was measured in both propagation directions. The measurements of each specimen were combined into one arrival time per path, except in the inversions of S3, as described below. Of the several onset-picking strategies \cite{K05,MS99}, the one used here takes as arrival time the point where the tangent at the steepest rise of the first strong lobe of the stacked waveform crosses zero.

\subsection{Inversion and comparison}
\label{sec:labinversion}

Each measured arrival time is described by a measurement model with a system delay, the travel time along the path, two offsets and an error:
\begin{equation}
t_p^{\mathrm{arr}}=t_{\mathrm d}+T_p+N_p\Delta_{\mathrm{face}}+g_p\Delta_{\mathrm{adj}}+e_p .
\label{eq:labmodel}
\end{equation}
Here, \(t_{\mathrm d}\) is the system delay, common to all paths, and \(T_p\) the travel time along the straight path \(p\). \(N_p\) is the number of end-face transducers of the path (0, 1 or 2), and \(g_p\) equals 1 for a path between adjacent transducers of the same ring and 0 otherwise. The offsets \(\Delta_{\mathrm{face}}\) and \(\Delta_{\mathrm{adj}}\) act on these two kinds of path, and \(e_p\) is a zero-mean error. The repeated measurements show that the size of this error depends on the kind of path. The paths fall into six classes by the positions of their two transducers. The timing-error variance \(\sigma_{\mathrm{obs},p}^{2}\) of path \(p\) in class \(k\) is
\begin{equation}
\sigma_{\mathrm{obs},p}^{\,2}=\frac{\sigma_k^2}{n_{\mathrm c}}+\sigma_0^2 ,
\label{eq:labnoise}
\end{equation}
where \(\sigma_k\) is the standard deviation of the travel times of class \(k\) between repeated measurements of the specimen, and \(n_{\mathrm c}\) is the number of measurements combined. The term \(\sigma_0\) is the standard deviation of an error that does not decrease when measurements are combined.

The system delay, the slownesses of the two materials, the two offsets and \(\sigma_0\) were calibrated on the single-mix specimens S3 and S4 and then held fixed. A weighted least-squares fit of \eqref{eq:labmodel} to 58 path arrival times estimated the delay, the slownesses and the offsets. The calibrated material velocities were 1200~m/s for the 4\% material and 1439~m/s for the 8\% material. S3 and S4 were also inverted, with a calibration that includes their own arrival times.

The spreads \(\sigma_k\) come from the repeated measurements of each specimen. For S1, they ranged from 0.46~\upmicro s for paths between opposite transducers of a ring to 4.03~\upmicro s for paths between neighbouring rings with transducers 60\textdegree\ apart in azimuth. The resulting \(\sigma_{\mathrm{obs},p}\) of S1 ranged from 0.62 to 2.39~\upmicro s, with an RMS value of 1.69~\upmicro s.

Four methods were applied to the same corrected travel times of each specimen, \(t_p^{\mathrm{obs}}=t_p^{\mathrm{arr}}-t_{\mathrm d}-N_p\Delta_{\mathrm{face}}-g_p\Delta_{\mathrm{adj}}\). All used straight rays and, as the prior, the uniform slowness that best fits these travel times. They also used 30 basis functions, formed with the five axial functions of Section~\ref{sec:specimen} as in the numerical tests but with radial--angular functions that are smooth on the axis: \(1-\rho^2\), \(\rho^2\), \(\rho(1-\rho^2)\cos\theta\), \(\rho^3\cos\theta\), \(\rho(1-\rho^2)\sin\theta\) and \(\rho^3\sin\theta\).

The proposed rule used the other settings of the straight-ray tests, with the \(\sigma_{\mathrm{obs},p}\) of \eqref{eq:labnoise} in the weights of \eqref{eq:3}. For the layered specimens, the size \(a\) in criterion~\eqref{eq:2} came from the known layered design. It was the smallest multiple of 0.05 above the RMS relative slowness variation of the three-layer structure with the two calibrated material velocities, 0.10 for both S1 and S2. For S3 and S4, \(a\) was 0.05, the smallest of these multiples. The proposed rule was also applied with a common size, \(a=0.05\) or \(a=0.10\), for all specimens.

Among the other methods, Tikhonov regularization with the L-curve (L-curve Tikhonov) used the weights of the proposed rule and took \(\lambda\) at the corner. SIRT (\(\omega=0.5\)) \cite{R18} started from the prior and stopped when the RMS residual reached the RMS of \(\sigma_{\mathrm{obs},p}\), or after 500 iterations. Weighted SIRT applied the same iteration to the travel times and sensitivities scaled by the square roots of the weights of the proposed rule, so that it uses the same per-path weights.

\begin{figure}[pos=!tb]
\centering
\includegraphics[width=\textwidth]{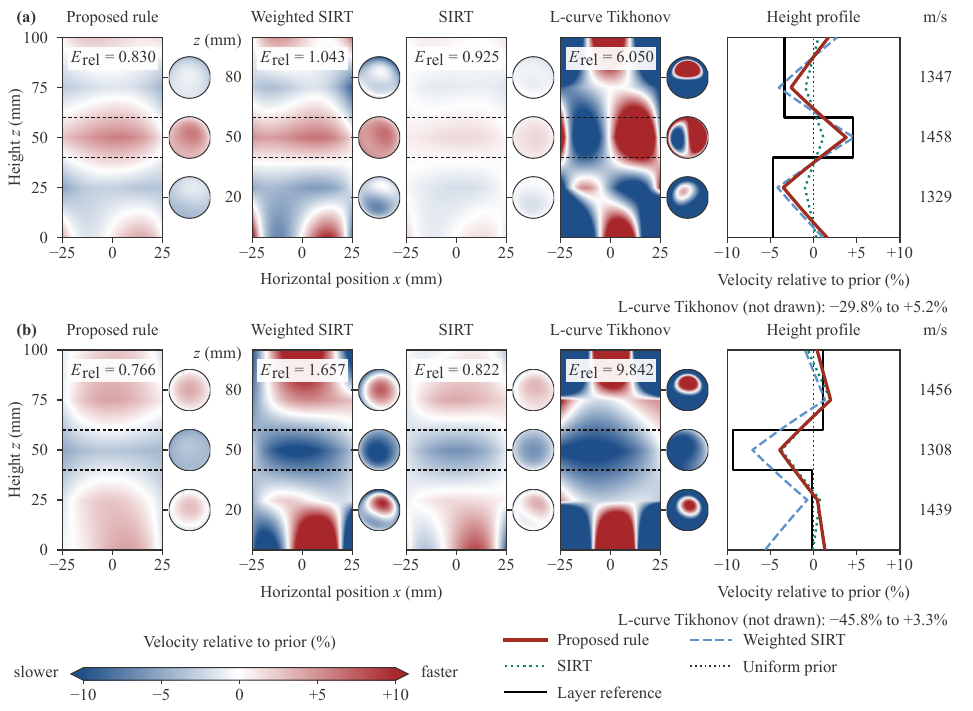}
\caption{Sections and height profiles of layered specimens: (a) S1; (b) S2. Vertical sections are at \(y=0\), horizontal disks have \(x\) rightward and \(y\) upward, dashes mark nominal interfaces, and colours clip at \(\pm10\)\%. Numbers at right give the single-layer path velocity in each layer of the same specimen. \(E_{\mathrm{rel}}\) is the full-field error relative to that of the uniform prior.}
\label{fig:lab_sections}
\end{figure}

Each reconstruction is read through its axial profile, the mean slowness over the cross-section at each of the five axial nodes. This profile is plotted as velocity, the reciprocal of the mean slowness (Fig.~\ref{fig:lab_sections}). A profile is flat when its five values are equal up to rounding. For a layered specimen, the extremum of a profile that is not flat is taken with the sign expected from the design. It is the node with the largest relative slowness for a slower middle layer and the smallest for a faster one. On the single-mix specimen S4, it is the node with the largest absolute value. A method recognizes the middle layer when its profile is not flat, the middle layer is faster than the outer layers in S1 and slower in S2, and the extremum lies at \(z^\ast=50\)~mm. On S4, a central extremum is a profile that is not flat with its extremum at \(z=50\)~mm. In a uniform synthetic field, a false middle layer is a profile that is not flat, with its extremum at 50~mm and a nonzero difference between the mean velocities of the middle and outer layers. This difference must have the same sign as the velocity deviation of the 50-mm node from the prior.

The reference for the errors is the three-layer structure with interfaces at the nominal heights. In each layer, the reference has the single-layer path velocity, measured on the paths within that layer of the same specimen. These single-layer paths are also among the 35 inverted paths. They give 1329, 1458 and 1347~m/s for S1 and 1439, 1308 and 1456~m/s for S2, in the lower, middle and upper layers. The error ratio \(E_{\mathrm{rel}}\) is the full-field error of a reconstruction against this reference, relative to the prior slowness, divided by the RMS variation of the reference about the uniform prior. The prior thus has \(E_{\mathrm{rel}}=1\). The recovered contrast \(C\) is the reconstructed difference between the mean slownesses of the middle and outer layers, as a percentage of that of the reference.

For S1 and S2, the layer velocity is the reciprocal of the mean slowness over the volume of a layer, bounded at the nominal interfaces. The non-axisymmetric share is the RMS of the relative slowness minus its mean over azimuth at each radius and height, divided by the RMS of the relative slowness, both over the volume. It is 0 for a reconstruction that is the same all round the axis, as the layered design is.

On the single-mix specimen S4, the measure is the RMS deviation from the prior, the spatial RMS difference between the reconstruction and the uniform prior, relative to the prior slowness. It is taken over the volume, over 36 vertical planes through the axis, 5\textdegree\ apart, and over horizontal disks at nine heights from \(z=0\) to 100~mm.

\begin{figure}[pos=!t]
\centering
\includegraphics[width=\textwidth]{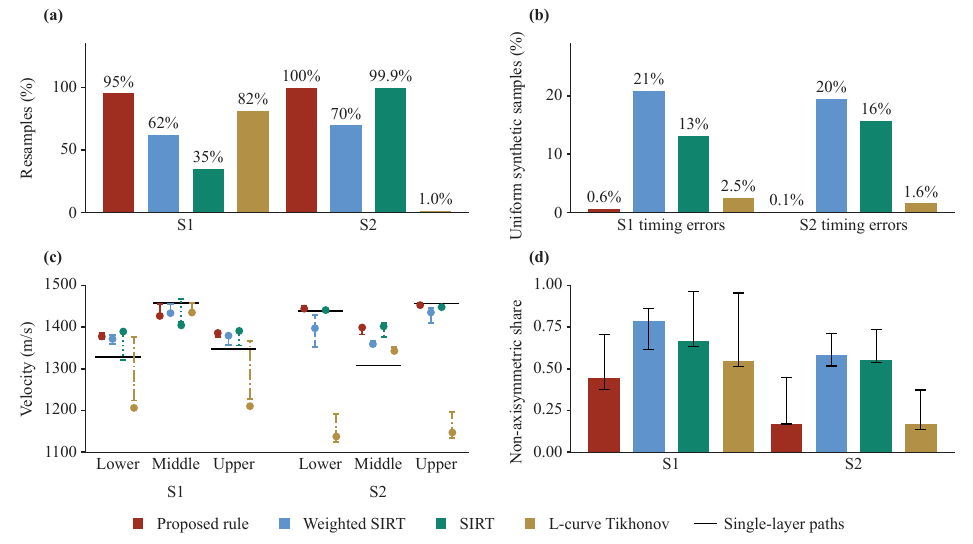}
\caption{Statistics for S1 and S2: (a) middle-layer recognition in 2000 resamples; (b) false middle layers in 2000 uniform synthetic samples; (c) layer velocities with single-layer references; (d) non-axisymmetric share. Circles in (c) and bars in (d) mark the recorded data, with whiskers spanning the 5th to 95th percentiles over the resamples.}
\label{fig:lab_evidence}
\end{figure}

For each specimen, the recorded waveforms were resampled 2000 times, and the picking and the four inversions were repeated. The ranges given below span the 5th to 95th percentiles of a reading over these resamples, each relative to the prior fitted to that resample (Fig.~\ref{fig:lab_evidence}(c) and (d)).

\smallskip

Synthetic travel times with known layers test layer recognition and false middle layers at the timing-error level of each specimen, with the prior fitted to each sample as for the measured data (Table~\ref{tab:lab_synthetic}). For S1, the fitted layer velocities are the outer and middle velocities fitted by straight paths to the corrected travel times of S1, 1356 and 1475~m/s. Four fields were used: the three-layer field with these velocities, the same field with the two velocities exchanged, and two uniform fields at these velocities. Each field received 1000 samples of independent Gaussian errors with the standard deviations \(\sigma_{\mathrm{obs},p}\) of S1 and 1000 samples with 0.8 times these values. All samples were inverted with \(a=0.05\), the value that the choice of \(a\) for the measured specimens gives for these fitted velocities. The weights and the score of the proposed rule used the standard deviations from which the errors of each sample were drawn.

\begin{table}[pos=!t]
\caption{Layer recognition, false middle layers and median error ratio in synthetic fields with the path timing-error standard deviations of S1. Section~\ref{sec:labinversion} defines a false middle layer. The error ratio \(E_{\mathrm{rel}}\) divides the full-field error against the true field by that of the uniform prior.}
\label{tab:lab_synthetic}
\centering
\footnotesize
\renewcommand{\arraystretch}{1.2}
\begin{tabular*}{\tblwidth}{@{\extracolsep{\fill}}lcccc@{}}
\toprule[0.75pt]
Method & Faster middle layer & Slower middle layer & False middle layer & Median \(E_{\mathrm{rel}}\), layered fields\\
 & (of 1000) & (of 1000) & (of 2000 uniform) & \\
\midrule[0.5pt]
Proposed rule & 981 & \phantom{0}981 & \phantom{0}12 & 0.829\\
Weighted SIRT & 999 & 1000 & 417 & 0.849\\
SIRT & 990 & \phantom{0}997 & 262 & 0.911\\
L-curve Tikhonov & 766 & \phantom{0}763 & \phantom{0}49 & 1.485\\
\bottomrule[0.75pt]
\end{tabular*}
\end{table}
The same construction for S2 used its fitted layer velocities, 1481 and 1330~m/s, and 1000 samples per field with the standard deviations \(\sigma_{\mathrm{obs},p}\) of S2, inverted with \(a=0.05\).

\begin{figure}[pos=!t]
\centering
\includegraphics[width=\textwidth]{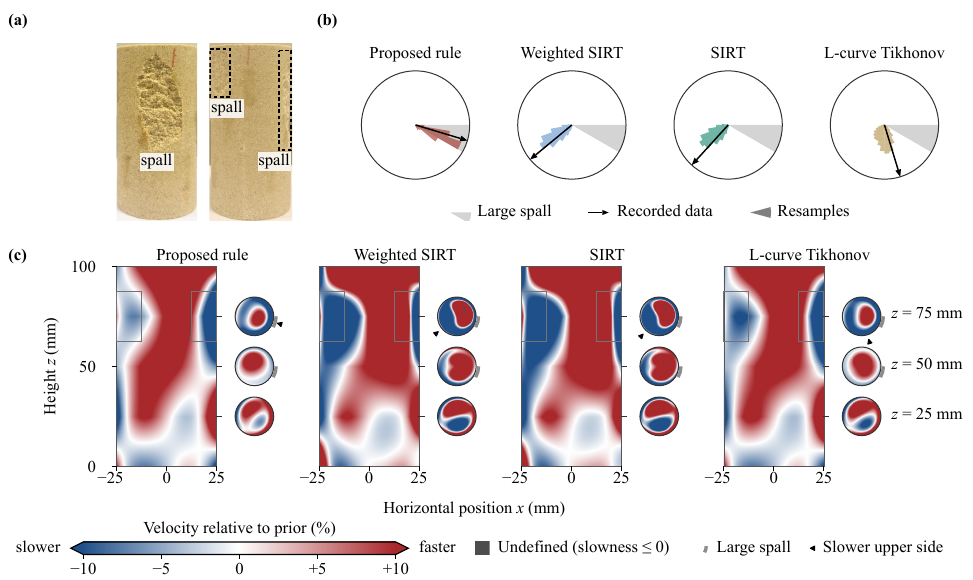}
\caption{Specimen S3: (a) front and side photographs; (b) slower-side directions; (c) vertical sections through the large spall and horizontal disks. Dark stains are couplant residue. The fields and the velocity differences used to obtain the directions are averaged over the two orientations in the specimen frame. Dashed boxes outline the spalls in the side photograph, solid boxes in (c) mark the spall-side (right) and opposite (left) regions, and grey sectors and arcs mark the large spall. The difference \(\Delta v\) is the mean velocity in the spall-side region minus that in the opposite region. Arrows and triangles mark the recorded slower upper side, coloured wedges show the distribution of resample directions, and colours clip at \(\pm10\)\%. In (b), offset 0 (the spall direction) points to the right, and negative offsets run clockwise.}
\label{fig:lab_no3}
\end{figure}

S3 was measured twice as mounted and once after a 180\textdegree\ turn about its axis. Each measurement was inverted on its own, with the spreads \(\sigma_k\) of S4 and \(n_{\mathrm c}=1\) in \eqref{eq:labnoise}. The fields, each in percent relative to the uniform prior of its measurement, were averaged in the specimen frame, first the two measurements as mounted, then this average and the measurement after the turn with equal weight. The resamples were averaged in the same way. The 30 basis functions vary around the axis only as \(\cos\theta\) and \(\sin\theta\). The sections therefore locate only the azimuth of a slower side, and a pattern that stays with the array changes sign in the specimen frame after the half turn and cancels in the average.

The spall direction is the azimuth of transducer 3 as mounted, at the edge of the large spall (Fig.~\ref{fig:lab_no3}(a)). In the averaged field, two upper regions of the vertical section through the axis and the spall are compared. Both span \(z=62.5\)--87.5~mm and distances of 12.5 to 25~mm from the axis, one on the side of the spall and the other on the opposite side. The opposite region lies at the azimuth of transducer 5 as mounted, next to the small spall. Their difference is \(\Delta v=\bar v_{\mathrm{sp}}-\bar v_{\mathrm{op}}\), where \(\bar v_{\mathrm{sp}}\) and \(\bar v_{\mathrm{op}}\) are the mean velocities in the spall-side and opposite regions. The same difference was taken in the 35 vertical planes through the axis at offsets of \(-85\)\textdegree\ to \(+85\)\textdegree\ from the spall direction, in 5\textdegree\ steps, counted negative from transducer 3 towards transducer 7. The direction of the slower upper side is the offset \(o\) at which the fit \(\beta_0+\beta_1\cos o+\beta_2\sin o\) to \(\Delta v\) over these planes is most negative. Where the reconstructed slowness was not positive in part of a region, \(\Delta v\) is undefined, and the fit and the counts below use only defined values. On the recorded data, this occurred in four of the 35 planes for weighted SIRT and two for SIRT, and in the plane through the spall in 25 and 6 of the 2000 resamples.

\subsection{Results}
\label{sec:labresults}

\subsubsection{Layered specimens S1 and S2}

The proposed rule placed the middle layer of S1 and S2 at \(z^\ast=50\)~mm with the correct sign and had the lowest error ratio of the four methods (Fig.~\ref{fig:lab_sections}). Its \(E_{\mathrm{rel}}\) was 0.830 on S1 and 0.766 on S2, against 0.925 and 0.822 for SIRT, 1.043 and 1.657 for weighted SIRT, and 6.050 and 9.842 for L-curve Tikhonov. SIRT and weighted SIRT also placed the extremum at 50~mm with the correct sign in both specimens, and L-curve Tikhonov did so in S1 but placed it at 100~mm with the wrong sign in S2.

Over 2000 resamples of S1, the proposed rule recognized the middle layer in 1907 (95\%), more than L-curve Tikhonov, weighted SIRT and SIRT with 1631, 1237 and 699 (82\%, 62\% and 35\%) (Fig.~\ref{fig:lab_evidence}(a)). In its other 93 resamples, it placed the extremum at an end face, as did the other three methods in all their other resamples. Its median \(E_{\mathrm{rel}}\) was the lowest, 1.139, against 1.880 for weighted SIRT, 2.164 for L-curve Tikhonov and 4.193 for SIRT. Its error was at most that of the best of the other three methods in 1896 resamples (95\%).

Over 2000 resamples of S2, the proposed rule recognized the middle layer in all 2000, against 1998, 1393 and 20 (99.9\%, 70\% and 1.0\%) for SIRT, weighted SIRT and L-curve Tikhonov. The median \(E_{\mathrm{rel}}\) of the proposed rule was the lowest, 0.779, against 0.908 for SIRT, 1.734 for weighted SIRT and 9.874 for L-curve Tikhonov. Its error was at most that of the best of the other three methods in 1994 resamples. With a common size \(a=0.05\) or \(a=0.10\) for all specimens, the proposed rule recognized both middle layers.

In uniform synthetic fields, the proposed rule produced a false middle layer less often than the other three methods (Fig.~\ref{fig:lab_evidence}(b) and Table~\ref{tab:lab_synthetic}). At the timing-error levels of S1 and S2, it did so in 0.6\% and 0.1\% of the samples with \(a=0.05\), against 2.5\%--21\% and 1.6\%--20\% for the other methods. With known layers and the \(\sigma_{\mathrm{obs},p}\) of S1, the proposed rule recognized the middle layer in 981 of 1000 samples of each field (Table~\ref{tab:lab_synthetic}) and kept the prior field in the others. SIRT and weighted SIRT recognized the layer in more of these samples. With 0.8 times these standard deviations, the proposed rule recognized the middle layer in all 2000 layered samples. With the \(\sigma_{\mathrm{obs},p}\) of S2, the proposed rule recognized the faster and the slower middle layer in 1000 of 1000 samples each.

Over the resamples, the layer velocities of the proposed rule had ranges 5 to 23~m/s wide (Fig.~\ref{fig:lab_evidence}(c), drawn at the prior of the recorded data). The ranges of the other three methods were 5 to 151~m/s wide, and the range of the proposed rule was the narrowest in three of the six layers. The proposed rule gave 1378, 1427 and 1386~m/s in the lower, middle and upper layers of S1 and 1444, 1399 and 1453~m/s in S2. In five of the six layers, another method came closer to the single-layer path velocity. The recovered contrast \(C\) was 37\% for the proposed rule, 48\% for weighted SIRT, 12\% for SIRT and 213\% for L-curve Tikhonov in S1, and 33\%, 40\%, 28\% and \(-177\)\% in S2.

The proposed rule had the smallest non-axisymmetric share in S1, 0.446 against 0.548--0.786 for the other three methods (Figs.~\ref{fig:lab_sections} and~\ref{fig:lab_evidence}(d)). In S2, its share of 0.171 equalled that of L-curve Tikhonov, against 0.553 for SIRT and 0.581 for weighted SIRT. Over the resamples, its share ranged from 0.37 to 0.70 in S1 and from 0.17 to 0.45 in S2.

\subsubsection{Specimen S3 with surface spalls}

\looseness=-1\relax After averaging over the two orientations, the proposed rule found the upper part slower on the side of the large spall (Fig.~\ref{fig:lab_no3}(c)). On the recorded data, its \(\Delta v\) in the plane through the spall was \(-5.7\) percentage points, and it was negative in 1999 of the 2000 resamples. The direction of its slower upper side was \(-17\)\textdegree, within the azimuths of the large spall between transducers 7 and 3, \(-30\)\textdegree\ to 0\textdegree\ (Fig.~\ref{fig:lab_no3}(b)). The direction lay within these azimuths in 1649 of the 2000 resamples. Weighted SIRT and SIRT found the upper part faster on the spall side, with \(\Delta v\) of \(+37.3\) and \(+32.4\) percentage points. Their \(\Delta v\) was negative in 1 of 1975 and 1 of 1994 resamples. Their directions were \(-140\)\textdegree\ and \(-132\)\textdegree, and lay within the azimuths of the large spall in none of the 2000 resamples. L-curve Tikhonov had a \(\Delta v\) of \(-1.0\) percentage points, negative in 1003 of the 2000 resamples. Its direction was \(-73\)\textdegree, within the azimuths of the large spall in 3 of the 2000 resamples. Taken alone on the recorded data, each of the three measurements gave \(\Delta v<0\) for the proposed rule, and only the second measurement as mounted did so for the other three methods.

\subsubsection{Specimen S4 without visible defects}
\begin{figure}[pos=!t]
\centering
\includegraphics[width=\textwidth]{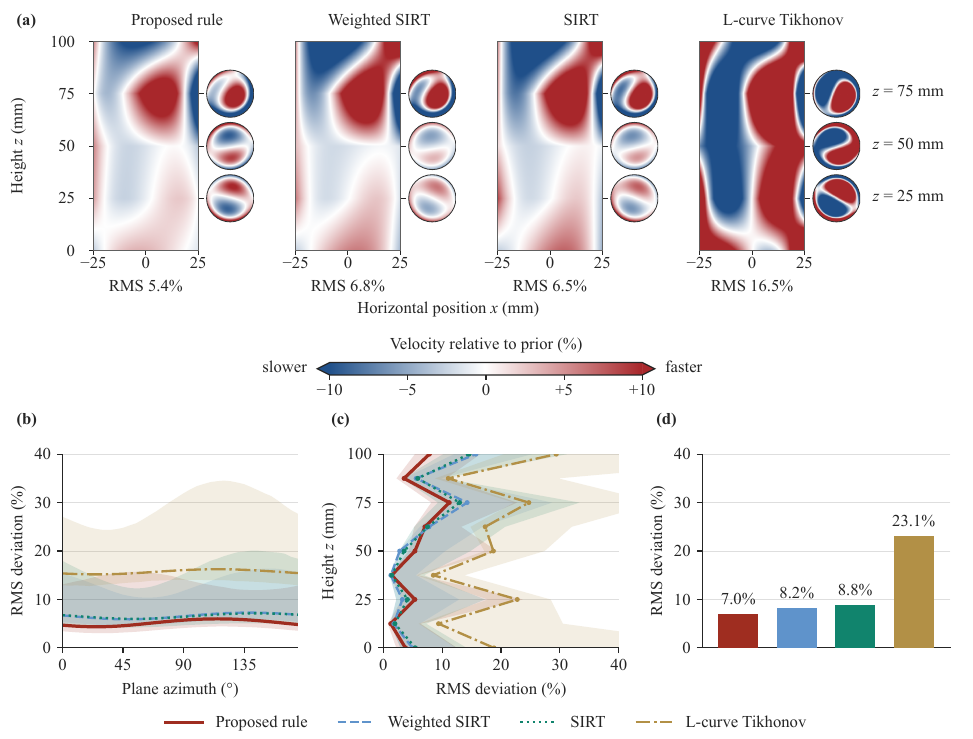}
\caption{Single-mix specimen S4: (a) sections at \(y=0\) and horizontal disks; (b) RMS deviation in vertical planes; (c) RMS deviation in horizontal disks; (d) median volume RMS deviation across 2000 resamples. The vertical section in (a) is the plane at azimuth 0\textdegree\ in (b). Colours clip at \(\pm10\)\%, lines mark recorded data, and bands span the 5th to 95th percentiles over the resamples and clip at 40\%. Values below the sections in (a) give the RMS deviation from the prior over the whole specimen.}
\label{fig:lab_no4}
\end{figure}

On S4, the proposed rule deviated least from the uniform prior over the volume and in each of the 36 vertical planes through the axis (Fig.~\ref{fig:lab_no4}(a) and (b)). Its RMS deviation over the volume was 5.4\%, against 6.5\%, 6.8\% and 16.5\% for SIRT, weighted SIRT and L-curve Tikhonov. In 857 of the 2000 resamples, it was the smallest of the four methods in all 36 planes, and in 1412 it was the smallest over the volume. Its median over the resamples was 7.0\%, against 8.2\%, 8.8\% and 23.1\% for weighted SIRT, SIRT and L-curve Tikhonov (Fig.~\ref{fig:lab_no4}(d)). Both ends of its range over the resamples, 3.9\%--14.5\%, were lower than those of SIRT and L-curve Tikhonov, and its upper end was higher than that of weighted SIRT. On the recorded data, the proposed rule placed the extremum at the end face, \(z=100\)~mm. It gave a central extremum in 4 of 2000 resamples (0.2\%), fewer than SIRT (30) and weighted SIRT (31) and more than L-curve Tikhonov (0).

Over the heights, the proposed rule deviated least at six of the nine heights, at \(z=0\) and 12.5~mm and from 62.5 to 100~mm (Fig.~\ref{fig:lab_no4}(c)). At \(z=25\), 37.5 and 50~mm, weighted SIRT deviated less, and SIRT did so at 25 and 50~mm. Over the resamples, the proposed rule had the smallest deviation at each of the six heights in 1199 to 1996 of the 2000 resamples. With the common size \(a=0.10\), the proposed rule gave an RMS deviation from the prior of 5.5\% of the prior slowness on S4, again with the extremum at \(z=100\)~mm.

\section{Discussion}
\label{sec:discussion}

\begin{figure}[pos=!t]
\centering
\includegraphics[width=\textwidth]{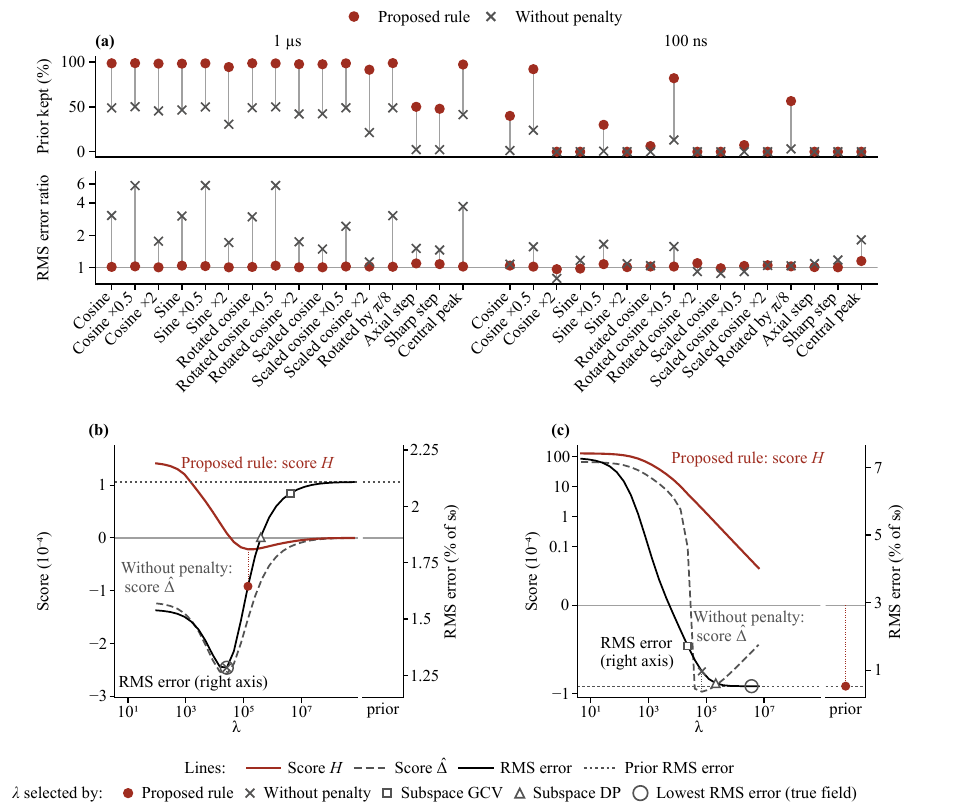}
\caption{Effect of the variance penalty on regularization parameter selection: (a) prior retention and RMS error ratios to the best conventional method across 16 fields at both timing-error levels; (b) doubled cosine field at 100~ns; (c) half-amplitude rotated-cosine field at \(1\)~\upmicro s. (b) and (c) each show the data set whose method errors are closest to the RMS errors of its condition. \(\widehat\Delta\) and \(H\) are the scores of Eqs.~\eqref{eq:riskdiff} and~\eqref{eq:score}, and Subspace GCV and DP are applied within the estimation subspace.}
\label{fig:mechanism}
\end{figure}

In ultrasonic tomography of geomaterials, the regularization parameter controls whether a layer or a defect appears in the reconstructed field, and conventional criteria choose it from quantities estimated from the travel times. The criteria do not account for the scatter of these quantities, and when the travel times carry little information, this scatter can move the choice away from the prior field, as for GCV within the estimation subspace in Fig.~\ref{fig:mechanism}(c). Like the methods of \cite{CG06,M10}, the proposed rule penalizes an unbiased estimate of the expected squared error, and because the prior field is one of its choices, the penalty also decides whether the field is updated (Fig.~\ref{fig:mechanism}(a)). Bayesian tomography of concrete reports the uncertainty of the field through posterior statistics \cite{R11}, whereas the proposed rule uses the uncertainty of its error estimate to choose between the prior field and an update. In the data set of Fig.~\ref{fig:mechanism}(c), the prior field was nearly the best choice, but the estimated reduction in error exceeded zero at some values of \(\lambda\). Without the penalty, the rule would have updated the field and increased its error, whereas the penalty kept the prior field. In the data set of Fig.~\ref{fig:mechanism}(b), whose travel times carry more information, the penalty moved the choice to stronger regularization than the value of \(\lambda\) with the lowest error. The error of the rule still stayed below those of GCV and the discrepancy principle within the estimation subspace. The rule also produced the fewest false middle layers in uniform synthetic fields (Section~\ref{sec:labresults}), as expected when the penalty keeps the prior field. In the numerical tests, the best conventional method changed with the field and the timing-error level, and in measurements on geomaterials the true field that would identify it is not available. The proposed rule removes this choice. One procedure applies to every data set and keeps the uniform prior field when the travel times carry little information about the field.

In iterative linearized inversion, criteria such as GCV and the L-curve are applied to the linearized problem at each iteration, so the selected parameter can change between iterations \cite{FO04}, or each tested parameter value is held fixed until convergence \cite{WPP09}. The bent-ray iteration holds the regularization parameter selected at the prior field fixed and keeps an estimate only when the rays retraced through it leave the paths used and the stopping tests unchanged. Every kept estimate is thus consistent with its own rays. The iteration also treats the numerical errors of the predicted travel times as an additional variance, as in the approximation-error approach \cite{R10}. For monitoring, joint inversion couples the data sets by a temporal penalty, which also acts across a step and can smooth it \cite{LIT12}. Other studies pooled data over preset periods \cite{LIT06} or analysed each detected window separately \cite{MA25}. Differencing independently reconstructed fields detects a change only when it exceeds how much these fields vary when nothing changes. Change-point pooling takes the boundaries from the travel times and averages the data sets only between them, so neither a penalty nor a pooled segment spans a detected change. Each period of unchanged state is thus estimated from all of its data sets. At 1~\upmicro s with fixed paths, the scan of change-point pooling detected fewer steps in the fields of joint inversion than in the travel times (Section~\ref{sec:timelapse}), so testing the travel times before the inversion raises the detection rate. With Gaussian timing errors, the detection rate of a specified change can be predicted before the measurements, so the number of data sets of a campaign can be planned. The rule and the change detector use the timing-error standard deviation of each path, which can be measured for each setup as in the laboratory tests. Continuous monitoring of curing or loaded specimens will test change-point pooling and the bent-ray iteration on measured sequences.

\FloatBarrier
\section{Conclusions}
\label{sec:conclusion}

This study combined adaptive regularization, a bent-ray iteration with final ray retracing and change-point pooling in one procedure for ultrasonic travel-time tomography and monitoring of geomaterials. The proposed rule selects the regularization parameter of each data set from its travel times, or keeps the uniform prior field.

For single data sets, the proposed rule came close to the best conventional method of each condition, a method that can be identified only with the true field. Over 32 straight-ray conditions, its largest RMS error ratio to this method was 1.149, against 1.620--3.195 for the six conventional methods.

In simulated monitoring sequences with 16 data sets and false-alarm rates of 4.2\%--4.9\% in no-change sequences, change-point pooling detected 97.4\% of the steps at 1~\upmicro s with fixed paths, against at most 60.6\% for joint inversion with the same scan. At 100~ns, the ratio of its change error to that of the better joint inversion was 0.61 with fixed paths and 0.47 with changing paths, and the ratio of its stable-segment error to that of inverting each data set alone was 0.47--0.55. The detection rates predicted from the Gaussian timing errors were within 1.7 percentage points of the observed rates at 1~\upmicro s. Under bent rays, its stable-segment errors were lower than those of subspace and full-parameter joint inversion in all eight true stable intervals with estimates kept after the final ray retracing.

On two cured specimens with a faster and a slower middle layer, the proposed rule placed the layer correctly in 95\% and 100\% of 2000 resamples of the recorded waveforms, against 35\%--82\% and 1.0\%--99.9\% for the other three methods. In uniform synthetic fields at the timing-error levels of these specimens, it produced a false middle layer in at most 0.6\% of the samples, against 1.6\%--21\% for the others. Against velocities measured on single-layer paths, it had the lowest full-field error ratio of four methods on the recorded data. On a single-mix specimen with two surface spalls, it placed the slower upper side within the azimuths of the large spall in 1649 of 2000 resamples, against 0--3 for the other methods. On a specimen without visible defects, it deviated least of the four methods from the uniform prior.

Ultrasonic tomography of geomaterials can thus adapt its regularization to each data set and its pooling to each monitoring sequence, with one rule selecting the regularization parameter in every test.

\section*{CRediT authorship contribution statement}
\textbf{Shuijin~Bi:} Data curation, Formal analysis, Investigation, Methodology, Writing -- original draft, Writing -- review and editing. \textbf{Qingchun~Hu:} Funding acquisition, Writing -- review and editing. \textbf{Longjun~Dong:} Resources, Writing -- review and editing. \textbf{Hui~Wei:} Resources, Writing -- review and editing. \textbf{S\'ergio~D.~N.~Louren\c{c}o:} Conceptualization, Funding acquisition, Writing -- review and editing.

\section*{Declaration of competing interests}
The authors declare that they have no known competing financial interests or personal relationships that could have appeared to influence the work reported in this paper.

\section*{Data availability}
The recorded waveforms and the other data that support the findings of this article are available from the corresponding author on reasonable request.

\section*{Declaration of generative AI and AI-assisted technologies in the manuscript preparation process}
During the preparation of this work, the authors used Claude (Anthropic) for code review, typesetting, and language editing. The authors take full responsibility for the content of the published article.

\section*{Acknowledgements}
This work was supported by a Seed Fund for Collaborative Research (University of Hong Kong) (2407102586) and the National Natural Science Foundation of China (52604230).

\end{document}